\documentclass[10pt,aps,prd,nofootinbib,twocolumn,superscriptaddress,floatfix,notitlepage]{revtex4-2}

\usepackage[dvipsnames]{xcolor}
\usepackage{graphicx}
\usepackage{amsmath,amsfonts,amssymb}
\usepackage[breaklinks,colorlinks,urlcolor=Plum,citecolor=MidnightBlue,linkcolor=WildStrawberry]{hyperref}
\usepackage{enumitem}
\usepackage{orcidlink}
\usepackage{array}
\usepackage{tabularx}
\usepackage{bbm}

\newcommand{\td}[0]{\mathrm{d}}

\newcommand{\Tvec}[1]{\vec{\mathbb{T}}_{\rm {#1}}}

\newcommand{\Lmat}[1]{\mathbb{L}}
\newcommand{\BRDFb}[0]{{\rm BRDF}_b}

\newcommand{\papertitle}{Is there coherence in baffle backscattering of ground-based gravitational wave detectors?}

\begin{document}

\title[]{\papertitle}
\author{M.~Andrés-Carcasona\orcidlink{0000-0002-8738-1672}}
\email{mandresc@mit.edu}
\affiliation{LIGO Laboratory, Massachusetts Institute of Technology, Cambridge, MA 02139, USA}
\affiliation{Kavli Institute for Astrophysics and Space Research, Massachusetts Institute of Technology, Cambridge, MA 02139, USA}
\author{C.~Fernando\orcidlink{0009-0004-6092-2135}}
\affiliation{LIGO Laboratory, Massachusetts Institute of Technology, Cambridge, MA 02139, USA}
\author{A.~Effler\orcidlink{0000-0001-8242-3944}}
\affiliation{LIGO Livingston Observatory, Livingston, LA 70754, USA}
\author{A.~Kontos\orcidlink{0000-0002-1347-0680}}
\affiliation{Bard College, Annandale-On-Hudson, NY 12504, USA}
\author{A.~Ananyeva~\orcidlink{0009-0003-3862-4652}}
\affiliation{LIGO Laboratory, California Institute of Technology, Pasadena, CA 91125, USA}
\author{E.~Chick~\orcidlink{0009-0008-3606-4459}}
\affiliation{School of Physics and Astronomy, University of Birmingham, Birmingham B15 2TT, United Kingdom}
\author{M.~Evans\orcidlink{0000-0001-8459-4499}}
\affiliation{LIGO Laboratory, Massachusetts Institute of Technology, Cambridge, MA 02139, USA}
\author{A.~F.~Helmling-Cornell\orcidlink{0000-0002-7709-8638}}
\affiliation{Bard College, Annandale-On-Hudson, NY 12504, USA}
\author{H.~Yamamoto\orcidlink{0000-0001-6919-9570}}
\affiliation{Institute of Science Tokyo, Ookayama, Meguro, Tokyo, 152-8550, Japan}

\begin{abstract}
We investigate whether coherent backscattering from multiple beamtube baffles can significantly modify the scattered light noise of ground-based gravitational wave detectors. Using FFT optical simulations, we show that fields scattered from different baffles can interfere strongly with the circulating cavity field, even when their complete speckle fields have little spatial overlap. For microscopic phases which are unknown, however, the phase averaged coherent coupling reduces to the conventional incoherent result while coherent effects broaden the distribution of possible couplings for individual realizations. Including correlated baffle motion further restricts coherent contributions, as nonlinear phase wrapping rapidly suppresses the relevant cross terms unless the relative motion remains highly correlated. We test these conclusions against different baffle surface statistics and apply the resulting framework to the Advanced LIGO MX107 shaker experiment. The measured excess can be reproduced by introducing coherence, but only if the recombined optical phases remain correlated over kilometer-scale distances, which is physically unlikely. We therefore find no generic mechanism requiring coherent enhancement and support incoherent addition as the appropriate baseline for baffle scattered light noise budgets.
\end{abstract}

\maketitle

\section{Introduction}
\label{sec:introduction}

Scattered or stray light is a technical noise source in gravitational wave detectors. Light leaving the nominal optical path can interact with surrounding surfaces and recombine with the main interferometer field, converting motion of the scattering surface into apparent displacement noise. This mechanism has been studied since the early design of LIGO and Virgo~\cite{Thorne89,Flanagan94,Flanagan95,FlanaganThorne95_Diff,Brisson98,Vinet96,Vinet97}, and has been observed and mitigated in operating detectors~\cite{Accadia:2010zzb,LIGO:2020zwl,Was:2020ziy,Longo:2021avq,Ballester:2021bua,Andres-Carcasona:2022imx,Longo:2020onu,Longo:2023vac,Bianchi:2021unp,aLIGO:2020wna,Soni:2023kqq,Capote:2024rmo}. It remains particularly relevant as detector sensitivities improve and previously subdominant technical noise sources become increasingly important~\cite{LIGO:2026ika,LIGO:2026gzb,Polini:2026wls}.

An important class of scattering surfaces is the train of baffles installed inside the beamtubes. These baffles intercept light scattered from the test masses and prevent its uncontrolled propagation through the vacuum beamtube, but in doing so they themselves become possible secondary scatterers. Motion of a baffle changes the optical path followed by the scattered field and can therefore modulate the small fraction that couples back into the arm cavity. Analytical estimates of this process were developed during the original LIGO and Virgo baffle designs~\cite{Thorne89,Flanagan94,Flanagan95,FlanaganThorne95_Diff,Vinet96,Vinet97,Brisson98}, and FFT simulations subsequently demonstrated that the actual modal coupling can vary substantially between different realizations of a rough scattering surface~\cite{Day2013}. Similar methods have since been used to estimate baffle scattered-light noise for present and future detectors~\cite{Romero-Rodriguez:2022mje,Andres-Carcasona:2023qom,Andres-Carcasona:2025xwq,Andres-Carcasona:2026prv,Macquet:2022simsVirgo,Andres-Carcasona:2024hel,Andres-Carcasona:2026ahe}.

When many baffles contribute simultaneously, however, an additional question arises. Noise budgets generally treat the contribution from different baffles as statistically independent and add their powers incoherently~\cite{Thorne89,Flanagan94,Flanagan95,FlanaganThorne95_Diff,Andres-Carcasona:2023qom,Andres-Carcasona:2025xwq,Andres-Carcasona:2026wbq,Chick:2026qmp,Andres-Carcasona:2026ahe}. This is a natural approximation when the relative optical phases and the motions of different scatterers are uncorrelated, but the underlying process can in principle have some coherence. Coherent effects in scattered-light noise have been recognized~\cite{Vinet96,Vinet97}, but whether interference between the large number of beamtube baffle paths survives strongly enough to alter the usual incoherent estimate has not been established. Moreover, two distinct forms of coherence enter the problem. The complex optical amplitudes scattered from different baffles must have suitable relative phases, while the baffle motions must also remain sufficiently correlated for the corresponding time dependent cross terms to survive. Large motion introduces the nonlinear phase wrapping characteristic of scattered-light noise~\cite{Ottaway:2012oce}, which can partially destroy these correlations.

This question has acquired particular relevance from a recent Advanced LIGO~\cite{LIGOScientific:2014pky} shaker experiment in which a controlled excitation was applied to the beamtube around baffle MX107~\cite{Chick:2026qmp}. The measured response was larger than the conventional scattered-light prediction by a factor of several, motivating the possibility that neglected coherent contributions could account for part of the discrepancy. The experiment therefore provides a useful opportunity to ask a more general question: under what conditions can coherence between beamtube baffles significantly modify the scattered-light noise predicted by the incoherent approximation?

In this work we address this question at both the optical and mechanical levels. We first use the FFT-based Stationary Interferometer Simulation (SIS)~\cite{Romero21} code to calculate the complete complex field scattered from individual baffles and its projection onto the circulating cavity mode. A single baffle calculation is benchmarked against the analytical Thorne--Flanagan estimate and the earlier FFT study of Ref.~\cite{Day2013}. We then extend the calculation to multiple baffles and distinguish the spatial coherence of the complete returning speckle fields from the interference of their scalar modal amplitudes. We subsequently generalize the scattered-light formalism of Ref.~\cite{Andres-Carcasona:2026wbq} to retain the complete cross-spectral matrix between moving baffles, allowing optical and mechanical coherence to be treated within the same framework. The sensitivity of the result to the assumed baffle surface statistics is tested using different spatial PSD models and measurements of an Advanced LIGO baffle surface.

Finally, we apply this framework to the MX107 shaker experiment~\cite{Chick:2026qmp}. Because the complete microscopic optical phase of every scattering path cannot presently be resolved for the full baffle train, we treat these phases statistically. We find that the incoherent approximation gives the correct phase averaged optical coupling when the microscopic phases are unconstrained, although coherent interference substantially broadens the range of possible couplings for individual realizations. Mechanical coherence alone is likewise insufficient to generate a systematic enhancement once the optical phases are randomized. The MX107 response can be reproduced coherently, but only when the recombined optical phases remain correlated over distances of order a kilometre. The analysis therefore shows that coherent baffle backscattering is possible and can be important for particular realizations, while also identifying the restrictive optical and mechanical conditions required for it to depart systematically from the conventional incoherent description.

\section{Optical coupling model}
\label{sec:coupling}

Light scattered by the test masses can illuminate the beamtube baffles and subsequently be scattered back toward the arm cavity. Only the component of this returning field that overlaps with the circulating optical mode can recouple to the interferometer. We model this process using SIS~\cite{Romero21}, retaining both the spatial structure and complex phase of the scattered fields. In this section, the baffles are treated as static elements that can clip the field and their displacement spectra are introduced later when constructing the scattered-light noise.

We use the same notation as SIS for the static fields that are obtained from the code as $\rm XXX-YY-Z$, where $\rm XXX$ denotes the mirror (ITM or ETM), $\rm YY$ the side (AR for antireflective and HR for highly reflective) and $\rm Z$ the direction (i for incoming and o for outgoing). Any field with a subscript different than this is a derived quantity. We also define the restricted inner product as 
\begin{equation}\label{eq:inner_product}
    \langle a, b \rangle_{\mathcal{A}} = \int_{\mathcal{A}} a^* b~\td A\, .
\end{equation}

\subsection{Single-baffle scattering and recoupling}
\label{sec:single_baffle}

We first consider a single baffle located at a longitudinal position $z_b$ from the ITM. Starting from the locked arm cavity, the circulating field leaving the ITM is propagated to the baffle plane,
\begin{equation}
    E_b(\mathbf r)
    =
    \mathcal{P}_{{\rm ITM}\rightarrow b}
    \left[E_{\rm ITM-HR-o}\right](\mathbf r),
    \label{eq:field_baffle}
\end{equation}
where $\mathcal{P}$ denotes the FFT propagation operator. The power intercepted by the physical annular surface of the baffle, $\mathcal A_b=\{(x,y):R_b^2\leq x^2+y^2\leq R^2 \}$, where $R_b$ denotes the inner radius of the baffle and $R$ the radius of the beamtube; is $P_b = \langle E_b,E_b\rangle_{\mathcal{A}_b}$.

In order to model the scattering off the baffle we follow the effective map construction of Ref.~\cite{Day2013}. A unitary surface map realization $\rho_b(\mathbf r)$ (see Appendix~\ref{app:baffle_maps} for the details on its construction) is used to generate the spatial phase structure of the field scattered back toward the ITM leaving the amplitude unmodified as
\begin{equation}
    {E}_{b}(\mathbf r)
    =
    \rho_b(\mathbf r)E_b^*(\mathbf r).
    \label{eq:baffle_unit}
\end{equation}

The complex conjugation reverses the incident wavefront in the propagation convention used here. The effective map determines the speckle realization, while its overall amplitude is fixed independently from the measured bidirectional reflectance distribution function (BRDF) of the baffle, $\BRDFb$. The total power scattered back toward the ITM can be estimated as
\begin{equation}
    P_{b\rightarrow {\rm ITM}}^{\rm BRDF}
    =
    \int_{\mathcal A_b}
    |E_b(\mathbf r)|^2
    \BRDFb
    \cos\vartheta(\mathbf r)
    \Omega_I(\mathbf r)\,\td A .
    \label{eq:brdf_return}
\end{equation}
where $\vartheta(\mathbf r)$ is the angle between the outgoing ray from the baffle element and the local baffle surface normal and $\Omega_I$ is the solid angle subtended by the ITM. For an ITM of radius $R_{\rm ITM}$,
\begin{equation}
    \Omega_I(\mathbf r)
    \simeq
    \frac{\pi R_{\rm ITM}^2 z_b}
    {\left(z_b^2+r^2\right)^{3/2}},
    \label{eq:solid_angle}
\end{equation}

The unit-amplitude scattered field of Eq.~\eqref{eq:baffle_unit} is then propagated back to the ITM,
\begin{equation}
    \hat{E}_{\rm ITM}
    =
    \mathcal P_{b\rightarrow {\rm ITM}}
    \left[\hat{E}_{b}\right],
\end{equation}
and rescaled so that the power falling inside the physical ITM aperture agrees with Eq.~\eqref{eq:brdf_return}. Defining
$\hat{P}_{I}= \langle \hat{E}_{\rm ITM},\hat{E}_{\rm ITM} \rangle_{\mathcal{A}_{\rm ITM}}$,
the required normalization is
\begin{equation}
    s_b
    =
    \sqrt{
    \frac{P_{b\rightarrow {\rm ITM}}^{\rm BRDF}}
         {\hat{P}_{I}}
    },
    \qquad
    E_{\rm ITM}=s_b \hat{E}_{\rm ITM}.
    \label{eq:normalization}
\end{equation}
Thus, the BRDF determines the total returned power while the surface realization controls how this power is distributed in amplitude and phase.

\begin{figure*}
    \centering
    \includegraphics[width=1.0\linewidth]{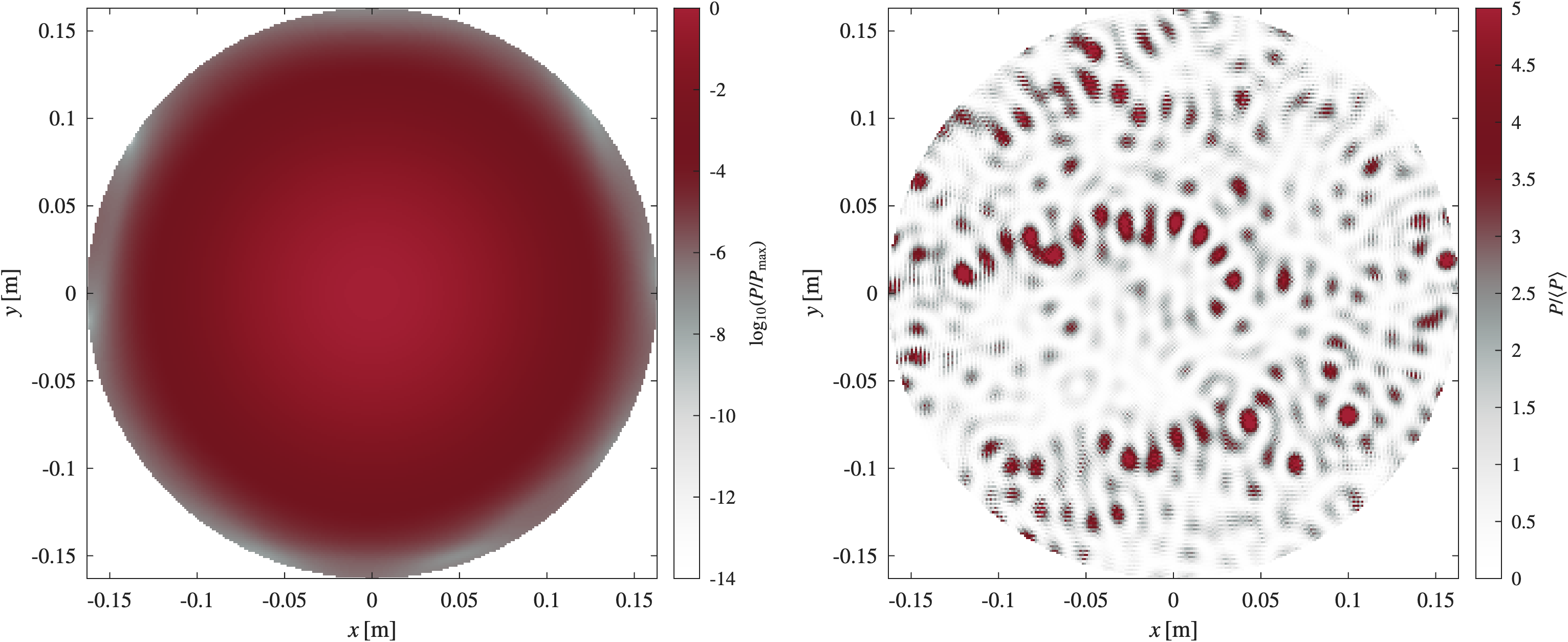}
    \caption{\textit{Left}: Two dimensional distribution of the power of the circulating field leaving the ETM (normalized to its maximum value) \textit{Right}: Two dimensional distribution of the scattered light field leaving the ETM (normalized to its average).}
    \label{fig:ETM_outgoing_fields}
\end{figure*}

To evaluate the actual recoupling, the returned field must be propagated through the same optical path as the circulating field. As in Ref.~\cite{Day2013}, the scattered field follows
\begin{equation}
    {\rm ITM}
    \rightarrow
    {\rm baffle}
    \rightarrow
    {\rm ITM}
    \rightarrow
    {\rm ETM},
    \label{eq:optical_path}
\end{equation}
including the reflection from the ITM and the subsequent reflection from the ETM. The resulting scattered field is therefore evaluated at the outgoing ETM plane, where it can be compared directly with the circulating field propagating in the same direction. Symbolically,
\begin{equation}
    E_{s}
    =
    \mathcal R_{\rm ETM}\,
    \mathcal P_{\rm ITM\rightarrow ETM}\,
    \mathcal R_{\rm ITM}
    \left[E_{\rm ITM}\right],
    \label{eq:scattered_field_etm}
\end{equation}
where $\mathcal R_{\rm ITM}$ and $\mathcal R_{\rm ETM}$ denote the corresponding test-mass reflection operators. An example of the circulating field and the scattered one after the ETM reflection is shown in Fig.~\ref{fig:ETM_outgoing_fields} (for the aLIGO representative parameters shown in Tab.~\ref{tab:single_baffle_parameters} and a white-noise baffle map as explained in Appendix~\ref{app:baffle_maps}). The scattered field shows a characteristic speckle pattern from the randomness of the surface map. 

\begin{table}[htbp] \caption{Reference parameters used for the single baffle calculations.} \label{tab:single_baffle_parameters} 
\begin{ruledtabular} 
\begin{tabular}{lcc} 
\textbf{Parameter} & \textbf{Symbol} & \textbf{Value} \\ \hline 
Arm length & $L_{\rm arm}$ & $3994.5~{\rm m}$ \\ 
Baffle position & $z_b$ & $3000~{\rm m}$ \\ 
Baffle inner radius & $R_b$ & $0.53~{\rm m}$ \\ 
Beamtube radius & $R$ & $0.60~{\rm m}$ \\ 
Test mass radius & $R_{\rm ITM}$ & $0.163~{\rm m}$ \\ 
Laser wavelength & $\lambda$ & $1064~{\rm nm}$ \\ 
Circulating power & $P_{\rm cav}$ & $400~{\rm kW}$ \\ 
Baffle BRDF & $\BRDFb$ & $0.01~{\rm sr}^{-1}$ \\ 
Backscattering angle & $\vartheta$ & $55^\circ$ \\ 
Baffle surface RMS & $\zeta_{\rm rms}$ & $1.5\lambda/\pi$ \\ 
Monte Carlo samples & $N$ & $5000$ \\ 
\end{tabular} 
\end{ruledtabular} 
\end{table}

The complex amplitude recoupled into the circulating mode is then
\begin{equation}
    a_b
    =
    \frac{\langle E_{\rm ETM-HR-o},E_{\rm s}\rangle_{\mathcal{A}_{\rm ETM}} }{P_{\rm cav}}\, ,
    \label{eq:single_amplitude}
\end{equation}
where $P_{\rm cav} = \langle E_{\rm ETM-HR-o},E_{\rm ETM-HR-o}\rangle_{\mathcal{A}_{\rm ETM}}$. We also define the corresponding power coupling factor as
\begin{equation}
    \epsilon^2
    \equiv
    |a_b|^2 .
    \label{eq:single_coupling}
\end{equation}
Equivalently, introducing the total scattered power at the ETM, $P_{s}=\langle E_s,E_s\rangle_{\mathcal{A}_{\rm ETM}}$, and the normalized spatial overlap
\begin{equation}
    \eta
    =
    \frac{
    |\langle E_{\rm ETM-HR-o},E_s\rangle_{\mathcal{A}_{\rm ETM}}|^2
    }{
    P_{\rm cav}P_{\rm s}
    },
    \label{eq:modal_overlap}
\end{equation}
one obtains
\begin{equation}
    \epsilon^2
    =
    \frac{P_{\rm s}}{P_{\rm cav}}\eta .
    \label{eq:coupling_factorization}
\end{equation}
This decomposition separates the fraction of circulating power returned by the baffle from the spatial mode matching of the returning speckle field.

Thorne and Flanagan~\cite{Thorne89,Flanagan94,Flanagan95,FlanaganThorne95_Diff} offered the following analytical expression to estimate the recoupled power
\begin{equation} \label{eq:TF_analytical}
    \epsilon^2 = \left(\frac{\lambda}{z_b}\right)^2\left( \frac{\td \mathcal{P}}{\td \Omega_{\rm ms}}\right)^2 \frac{\td \mathcal{P}}{\td \Omega_{\rm bs}}\delta \Omega_{\rm ms}\, ,
\end{equation}
where $\td \mathcal{P}/\td \Omega_{\rm ms}$ denotes the differential probability of a photon being scattered from the mirror into a solid angle $\td \Omega_{\rm ms}$, $\td \mathcal{P}/\td \Omega_{\rm bs}$ the differential probability of a photon being scattered from the baffle into a solid angle $\td \Omega_{\rm bs}$ and $\delta \Omega_{\rm ms}$ is the solid angle subtended by the baffle at the mirror. These probabilities are related to the BRDF of each surface as 
\begin{equation}
    \frac{\td \mathcal{P}}{\td \Omega} = \cos(\vartheta)~\mathrm{BRDF}\, .
\end{equation}

\begin{figure*}
    \centering
    \includegraphics[width=1.0\linewidth]{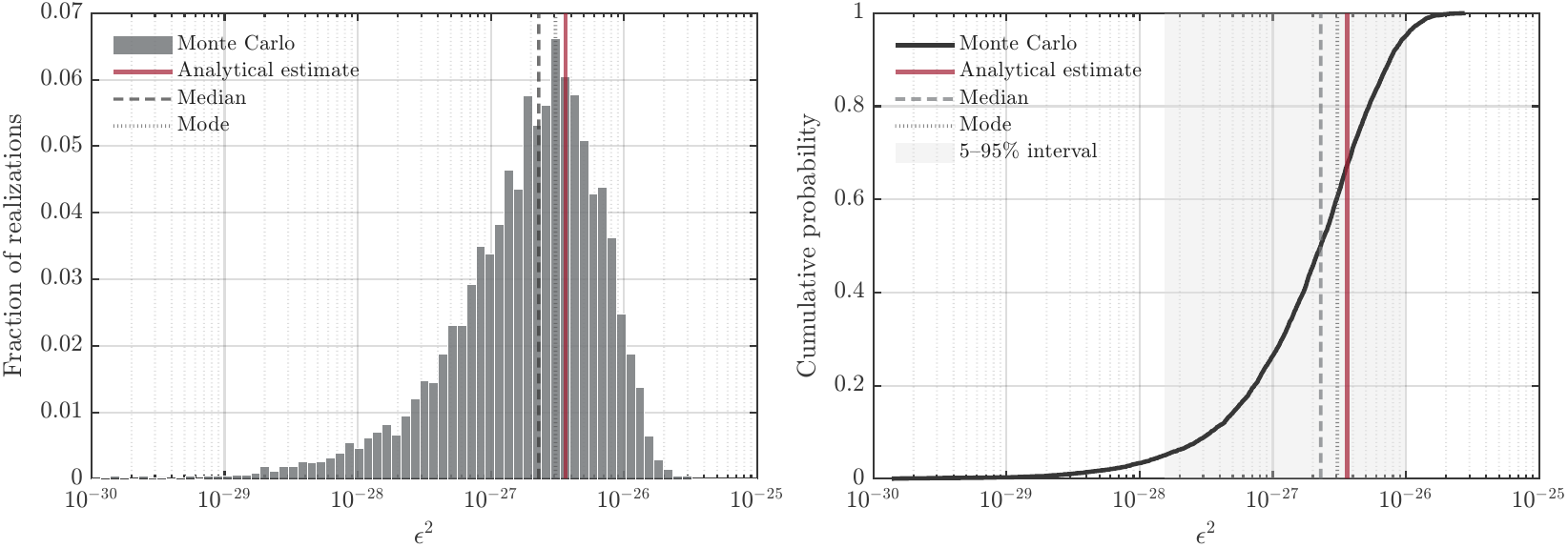}
\caption{Distribution of $5000$ Monte Carlo samples of a single baffle coupling factor $\epsilon^2$ alongside the Thorne and Flanagan analytical estimate. \textit{Left}: normalized Monte Carlo histogram. \textit{Right}: corresponding cumulative distribution.}
    \label{fig:Single_coupling_MC}
\end{figure*}

A first test is to take random maps of the baffle and numerically compute the coupling factor $\epsilon^2$ and compare it to the analytical Thorne and Flanagan expression (Eq.~\eqref{eq:TF_analytical}). This was originally done in Ref.~\cite{Day2013} with the Fast Fourier Transform Optical Simulation of Gravitational Wave Interferometers (FOG) code, but we reproduce the test here with SIS. For that, we create a FP cavity with aLIGO parameters (see Tab.~\ref{tab:single_baffle_parameters}) and run $N=5000$ Monte Carlo samples with different baffle map realizations. All simulations use a $2048\times2048$ FFT grid. The results are shown in Fig.~\ref{fig:Single_coupling_MC} and they indicate that each realization of the baffle map can yield a very different coupling. The central 90\% interval lies within $10^{-28}-10^{-26}$, which represents two orders of magnitude of difference. Interestingly, the analytical estimate reproduces the mode of the distribution in line with the conclusions of Ref.~\cite{Day2013}.  Because the real and imaginary parts of the modal amplitude are approximately independent Gaussian variables with equal variance due to the white noise model used for the baffles, the coupling factor follows approximately an exponential distribution.

These results indicate that while the analytical coupling estimate, which is typically used in straylight noise budgets~\cite{Andres-Carcasona:2023qom,Andres-Carcasona:2025xwq,CE_backscattering,Romero-Rodriguez:2022mje,Ottaway:2012oce}, provides a central measure of the distribution, there is a substantial fraction of surfaces that can actually provide a higher coupling.

\subsection{Coherent coupling from multiple baffles}
\label{sec:coherent_coupling}

We now extend the previous calculation to multiple baffles. In general the two scattered light fields should be added coherently before evaluating their coupling back into the cavity mode. We first consider two baffles located at
\begin{equation}
    z_{1,2}
    =
    z_{\rm mid}\mp\frac{d_{\rm baff}}{2},
\end{equation}
where $z_{\rm mid}$ is the middle position of the baffles and $d_{\rm baff}$ denotes their separation. Both baffles are included as physical apertures in the SIS model. Consequently, the field illuminating the farther baffle already includes the clipping produced by the first one, while on the return path the field scattered by the farther baffle is also propagated through the clear aperture of the nearest baffle.

Let $E_{{\rm ITM},1}$ and $E_{{\rm ITM},2}$ denote the two scattered fields reaching the ITM-HR-i plane, after all intermediate clipping, and
\begin{equation}
    P_i
    =
    \langle
    E_{{\rm ITM},i},
    E_{{\rm ITM},i}
    \rangle_{\mathcal A_{\rm ITM}}.
\end{equation}
The spatial coherence of the two returning fields is quantified through the normalized complex overlap
\begin{equation}
    \gamma_{12}
    =
    \frac{
    \langle
    E_{{\rm ITM},1},
    E_{{\rm ITM},2}
    \rangle_{\mathcal A_{\rm ITM}}
    }{
    \sqrt{P_1P_2}
    },
    \qquad
    0\leq |\gamma_{12}|\leq1 .
    \label{eq:gamma12}
\end{equation}
This quantity measures the similarity of the complete spatial fields arriving from the two baffles.

The fields are subsequently propagated through the common ITM--ETM optical path described in Sec.~\ref{sec:single_baffle}. Denoting the resulting scattered fields by $E_{s,i}$, the corresponding complex amplitudes coupled to the circulating mode are
\begin{equation}
    a_i
    =
    \frac{
    \langle
    E_{\rm ETM-HR-o},
    E_{s,i}
    \rangle_{\mathcal A_{\rm ETM}}
    }{
    P_{\rm cav}
    } .
    \label{eq:multi_amplitude}
\end{equation}
Reflection, propagation and projection onto the cavity mode are linear operations, such that propagating each contribution independently and subsequently adding the amplitudes $a_i$ is equivalent to propagating the coherently summed scattered field.

For $N_b$ baffles, the coherent coupling factor is therefore
\begin{equation}
    \epsilon_{\rm coh}^2
    =
    \left|
    \sum_{i=1}^{N_b}a_i
    \right|^2 ,
    \label{eq:epsilon_coh}
\end{equation}
while neglecting interference between different scattering paths gives the incoherent result
\begin{equation}
    \epsilon_{\rm inc}^2
    =
    \sum_{i=1}^{N_b}|a_i|^2 .
    \label{eq:epsilon_inc}
\end{equation}
For two baffles,
\begin{equation}
    \epsilon_{\rm coh}^2
    =
    |a_1|^2+|a_2|^2
    +2\,{\rm Re}\left[a_1^*a_2\right]
    =
    \epsilon_{\rm inc}^2
    +2\,{\rm Re}\left[a_1^*a_2\right].
    \label{eq:epsilon_two_baffles}
\end{equation}

The maximum relative importance of the interference term is conveniently quantified by
\begin{equation}
    \mathcal V_a
    =
    \frac{
    2|a_1||a_2|
    }{
    |a_1|^2+|a_2|^2
    },
    \qquad
    0\leq\mathcal V_a\leq1 .
    \label{eq:Va}
\end{equation}
Writing the relative modal phase as
\begin{equation}
    \Delta\phi_a
    =
    \arg(a_2)-\arg(a_1),
\end{equation}
Eq.~\eqref{eq:epsilon_two_baffles} can be expressed as
\begin{equation}
    \frac{\epsilon_{\rm coh}^2}
         {\epsilon_{\rm inc}^2}
    =
    1+\mathcal V_a\cos\Delta\phi_a .
    \label{eq:coh_inc_ratio_native}
\end{equation}
Therefore, $\mathcal V_a$ determines the maximum possible fractional correction to the incoherent coupling, whereas its actual magnitude and sign are determined by the relative phase.

It is important to distinguish $\mathcal V_a$ from the spatial coherence $|\gamma_{12}|$. The latter compares the complete scattered fields at the ITM, whereas $\mathcal V_a$ depends only on the magnitudes of their scalar projections onto the circulating cavity mode. Two speckle fields with very little spatial overlap can therefore still yield comparable values of $|a_1|$ and $|a_2|$, and hence $\mathcal V_a\simeq1$.

\begin{figure*}
    \centering
    \includegraphics[width=1.0\linewidth]{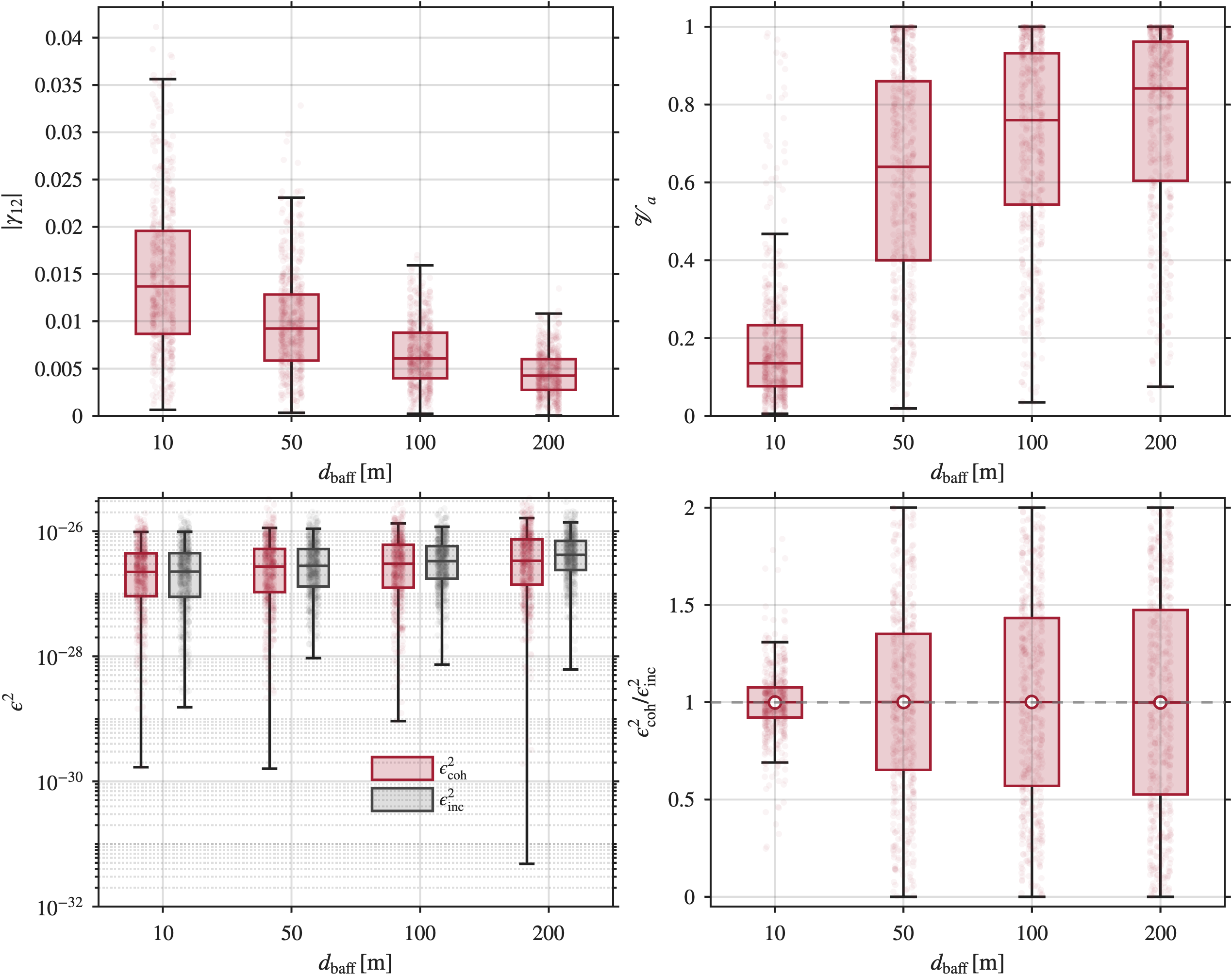}
    \caption{Two baffle coherence and coupling as a function of baffle separation. \textit{Top left}: spatial coherence $|\gamma_{12}|$. \textit{Top right}: modal interference factor $\mathcal V_a$. \textit{Bottom left}: coherent and incoherent coupling factors. \textit{Bottom right}: coherent to incoherent ratio marginalized over the microscopic relative phase.}
    \label{fig:two_baffle_coherence_summary}
\end{figure*}

For each baffle separation, we evaluate these quantities using 1000 Monte Carlo realizations, each consisting of a pair of statistically independent white noise baffle maps, with the remaining parameters fixed to the reference configuration of  Tab.~\ref{tab:single_baffle_parameters}. The midpoint of the baffle pair is fixed at $z_{\rm mid}=3000~{\rm m}$ and the separation is varied over $d_{\rm baff}=10$, $50$, $100$, and $200~{\rm m}$. The resulting distributions are shown in Fig.~\ref{fig:two_baffle_coherence_summary}.

The two measures of coherence display opposite trends. As shown in the top-left panel of Fig.~\ref{fig:two_baffle_coherence_summary}, the returning speckle fields have only a small spatial coherence, $|\gamma_{12}|\sim\mathcal O(10^{-2})$, which decreases further as the baffle separation increases. This behavior is expected as propagation over a larger relative distance increasingly decorrelates the spatial structure of the two scattered fields.

The modal quantity $\mathcal V_a$, shown in the top-right panel, instead increases strongly with separation. Its median rises from approximately $0.1$ at $10~{\rm m}$ to values close to unity for the largest separations. This does not imply that the complete scattered fields become more coherent. Rather, the two small projections onto the cavity mode become increasingly comparable in magnitude. The comparison between the two upper panels therefore illustrates why spatial coherence alone is insufficient to determine whether interference can modify the final recoupled power.

The lower-left panel compares the resulting coherent and incoherent coupling factors. Despite the potentially large values of $\mathcal V_a$, both distributions remain centered at approximately the same coupling scale for all separations, yet the coherent coupling has heavier tails increasing substantially the range of values that the coupling can have. Nonetheless, the median coherent-to-incoherent ratios are close to unity, while the coherent distribution becomes progressively broader as the separation increases. This indicates that interference does not produce a systematic enhancement or suppression of the coupling, but it can substantially change the coupling obtained for an individual realization.

There is an additional microscopic phase uncertainty which cannot be determined from the static optical model. A displacement much smaller than the optical wavelength is sufficient to change the phase accumulated along a scattering path by order unity. We therefore introduce an additional relative phase $\phi$ between the two modal amplitudes,
\begin{equation}
    a_1+a_2
    \longrightarrow
    a_1+e^{i\phi}a_2 ,
\end{equation}
for which
\begin{equation}
    \frac{\epsilon_{\rm coh}^2(\phi)}
         {\epsilon_{\rm inc}^2}
    =
    1+
    \mathcal V_a
    \cos\left(\Delta\phi_a+\phi\right).
    \label{eq:coh_inc_ratio_phase}
\end{equation}
In the absence of a mechanism fixing this microscopic phase, we take $\phi$ to be uniformly distributed over $[0,2\pi)$. For a given pair of modal amplitudes, this implies that
\begin{equation}
    \left\langle
    \frac{\epsilon_{\rm coh}^2}
         {\epsilon_{\rm inc}^2}
    \right\rangle_{\phi}
    =1,
    \qquad
    {\rm Var}_{\phi}
    \left(
    \frac{\epsilon_{\rm coh}^2}
         {\epsilon_{\rm inc}^2}
    \right)
    =
    \frac{\mathcal V_a^2}{2}.
    \label{eq:phase_average}
\end{equation}
For an ensemble of surface realizations the corresponding variance is therefore
\begin{equation}
    {\rm Var}
    \left(
    \frac{\epsilon_{\rm coh}^2}
         {\epsilon_{\rm inc}^2}
    \right)
    =
    \frac{\langle\mathcal V_a^2\rangle}{2}.
    \label{eq:phase_average_ensemble}
\end{equation}

The lower-right panel of Fig.~\ref{fig:two_baffle_coherence_summary} shows this phase-marginalized prediction. The mean remains exactly at the incoherent value for every separation, as required by Eq.~\eqref{eq:phase_average}, but the width increases markedly with $d_{\rm baff}$ as $\mathcal V_a$ approaches unity. At $10~{\rm m}$ the ratio remains tightly clustered around one, whereas for separations of $50$--$200~{\rm m}$ individual realizations can span almost the entire interval between complete destructive and constructive interference, $0\lesssim\epsilon_{\rm coh}^2/\epsilon_{\rm inc}^2\lesssim2$.

The relevant consequence is therefore not a systematic bias in the coupling predicted by the incoherent approximation. For an unconstrained microscopic phase, the incoherent result gives the correct phase averaged coupling, while optical coherence appears primarily as an additional realization dependent variance and an enhancement of the tails of the coupling distribution.

\section{Baffle motion and scattered-light strain noise}
\label{sec:motion}

The optical calculation of Sec.~\ref{sec:coherent_coupling} determines the complex amplitude recoupled from each baffle, but the noise measured by the detector is generated by the time-dependent motion of the scattering surfaces. The treatment of Ref.~\cite{Andres-Carcasona:2026wbq} includes the full nonlinear phase modulation produced by an individual scatterer and subsequently adds the noise from different baffles assuming their contributions to be statistically independent. Here we relax this last assumption and allow the motion of different baffles to be correlated.

\subsection{Coherent motion of multiple baffles}
\label{sec:coherent_motion}

For each baffle, we write the complex optical coupling obtained in Sec.~\ref{sec:coherent_coupling} as
\begin{equation}
    a_j=\epsilon_j e^{i\phi_j},
    \qquad
    \epsilon_j=|a_j|,
    \qquad
    \phi_j=\arg(a_j).
\end{equation}
A displacement $x_j(t)$ along the corresponding scattering path changes the optical phase by $4\pi x_j/\lambda$, such that the time-dependent fractional field contributed by the $j$th baffle is
\begin{equation}
    \delta a_j(t)
    =
    \epsilon_j e^{i\Phi_j(t)},
    \qquad
    \Phi_j(t)
    =
    \phi_j+\frac{4\pi}{\lambda}x_j(t).
    \label{eq:phase_baffle_j}
\end{equation}

Defining
\begin{equation}
    \mathbf q_j(t)
    =
    \begin{pmatrix}
        C_j(t)\\
        S_j(t)
    \end{pmatrix}
    =
    \begin{pmatrix}
        \cos\Phi_j(t)\\
        \sin\Phi_j(t)
    \end{pmatrix},
    \label{eq:qj_motion}
\end{equation}
the total backscattered field entering strain noise (see Sec.~\ref{sec:strain_noise}) is proportional to
\begin{equation}
    \mathbf q_{\rm bs}(t)
    =
    \sum_{j=1}^{N_b}\epsilon_j\mathbf q_j(t).
    \label{eq:qbs_sum}
\end{equation}
The corresponding cross-power spectral density between the quadratures associated with baffles $j$ and $k$ is
\begin{equation}
    \mathbf S_{jk}(f)
    =
    \begin{pmatrix}
        \mathcal{S}_{C_jC_k}(f) & \mathcal{S}_{C_jS_k}(f)\\
        \mathcal{S}_{S_jC_k}(f) & \mathcal{S}_{S_jS_k}(f)
    \end{pmatrix},
    \label{eq:Sjk}
\end{equation}
where the spectra are understood to refer to the fluctuating components of the corresponding time series. The complete backscattering matrix is therefore
\begin{equation}
    \mathbf S_{\rm bs}^{\rm coh}(f)
    =
    \sum_{j,k=1}^{N_b}
    \epsilon_j\epsilon_k
    \mathbf S_{jk}(f)
    \label{eq:Sbs_coh}
\end{equation}
and can be separated as
\begin{equation}
    \mathbf S_{\rm bs}^{\rm coh}
    =
    \mathbf S_{\rm bs}^{\rm inc}
    +
    \Delta\mathbf S_{\rm bs},
    \label{eq:Sbs_decomposition}
\end{equation}
with
\begin{align}
    \mathbf S_{\rm bs}^{\rm inc}
    &=
    \sum_j
    \epsilon_j^2\mathbf S_{jj},
    \label{eq:Sbs_inc}\\
    \Delta\mathbf S_{\rm bs}
    &=
    \sum_{j\neq k}
    \epsilon_j\epsilon_k\mathbf S_{jk}.
    \label{eq:Sbs_delta}
\end{align}
Equation~\eqref{eq:Sbs_inc} is precisely the statistically independent approximation, usually used~\cite{Andres-Carcasona:2026wbq}. Optical coherence alone is therefore insufficient to generate a coherent correction to the noise: if the motions of different baffles are statistically independent, $\mathbf S_{jk}=0$ for $j\neq k$ and consequently $\Delta\mathbf S_{\rm bs}=0$, independently of the values of $\epsilon_j$ and $\phi_j$.

If the motion is sufficiently large, the scattered-light phase becomes wrapped~\cite{Ottaway:2012oce}, and the coherence of the underlying displacements does not translate directly into coherence of the optical phase. This can be seen analytically by considering two jointly Gaussian stationary displacements with equal variance $\sigma_x^2$ and correlation coefficient $\rho_x$. Their relative dynamical phase is
\begin{equation}
    \delta\Phi_{12}(t)
    =
    \frac{4\pi}{\lambda}
    \left[x_1(t)-x_2(t)\right],
\end{equation}
with variance
\begin{equation}
    {\rm Var}(\delta\Phi_{12})
    =
    2\sigma_\Phi^2(1-\rho_x),
    \qquad
    \sigma_\Phi
    =
    \frac{4\pi}{\lambda}\sigma_x .
    \label{eq:relative_phase_variance}
\end{equation}
For Gaussian motion, the corresponding complex phase correlation is therefore
\begin{equation}
    \left\langle
    e^{i\delta\Phi_{12}}
    \right\rangle
    =
    \exp\left[
    -\sigma_\Phi^2(1-\rho_x)
    \right].
    \label{eq:wrapped_phase_coherence}
\end{equation}
Thus, even mechanically correlated baffles become effectively incoherent after phase wrapping if their motion contains a sufficiently large differential component. This motivates the parameter
\begin{equation}
    \Xi
    =
    \sigma_\Phi^2(1-\rho_x),
    \label{eq:Xi}
\end{equation}
such that coherent terms are expected to be strongly suppressed for $\Xi\gg1$, whereas they can survive for $\Xi\lesssim1$.

To quantify this behavior without introducing a particular detector response, we define the relative size of the coherent correction at the backscattering matrix level as
\begin{equation}
    \mathcal D_{\rm bs}
    =
    \left[
    \frac{
    \displaystyle
    \int_{f_1}^{f_2}
    \left\|
    \Delta\mathbf S_{\rm bs}(f)
    \right\|_F^2\,df
    }{
    \displaystyle
    \int_{f_1}^{f_2}
    \left\|
    \mathbf S_{\rm bs}^{\rm inc}(f)
    \right\|_F^2\,df
    }
    \right]^{1/2},
    \label{eq:Dbs}
\end{equation}
where $\|\cdot\|_F$ denotes the Frobenius norm. We evaluate Eq.~\eqref{eq:Dbs} using the same ensemble of $1000$ pairs of baffle map realizations generated in Sec.~\ref{sec:coherent_coupling} for the $100$ m separation, retaining the corresponding optical coupling magnitudes and phases. As a representative motion model we assume an ASD of the motion
\begin{equation}
    \sqrt{\mathcal{S}_x(f)}
    =
    \frac{A}{f^2},
    \qquad
    f\geq f_{\rm low},
    \label{eq:mock_motion}
\end{equation}
with $f_{\rm low}=0.1~{\rm Hz}$, and evaluate $\mathcal D_{\rm bs}$ over $1$--$100~{\rm Hz}$.

\begin{figure*}
    \centering
    \includegraphics[width=1.0\linewidth]{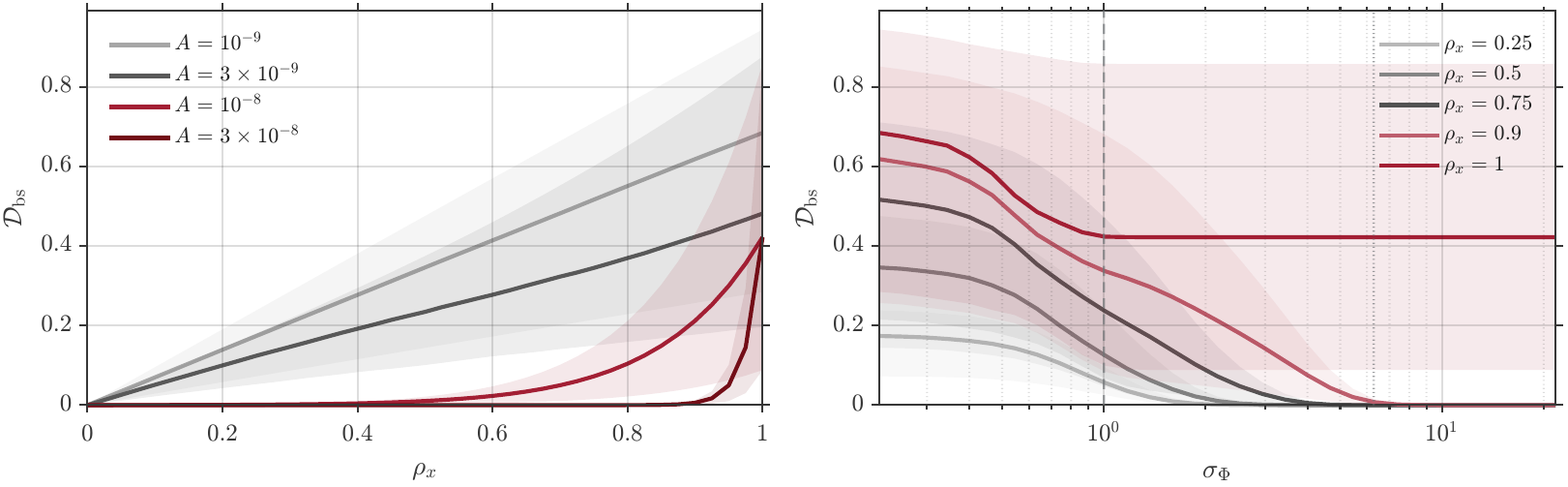}
    \caption{Relative coherent correction $\mathcal D_{\rm bs}$ for two baffles separated $d_{\rm baff} = 100$~m. Solid curves denote the median over the optical Monte Carlo realizations and shaded regions the $10$--$90\%$ interval. \textit{Left}: dependence on the mechanical coherence $\rho_x$ for different motion amplitudes $A$. \textit{Right}: dependence on the rms optical phase $\sigma_\Phi$ for different $\rho_x$.}
    \label{fig:motion_coherence}
\end{figure*}

The results are shown in Fig.~\ref{fig:motion_coherence}. In the weak-motion regime, $\sigma_\Phi\ll1$, the coherent correction increases approximately proportionally to the mechanical coherence. For example, for $A=10^{-9}~{\rm m}/\sqrt{\rm Hz}$, corresponding to $\sigma_\Phi\simeq0.22$, the median correction reaches $\mathcal D_{\rm bs}\simeq0.35$ already at $\rho_x=0.5$. The situation changes substantially once the motion becomes large enough to become phase-wrapped. For the reference amplitude $A=10^{-8}~{\rm m}/\sqrt{\rm Hz}$, for which $\sigma_\Phi\simeq2.17$, the same $\rho_x=0.5$ produces only $\mathcal D_{\rm bs}\simeq0.01$. At $\sigma_\Phi\simeq2.17$, the condition $\Xi\lesssim1$ requires approximately $\rho_x\gtrsim0.79$, explaining the rapid increase of the coherent correction only for strongly correlated motion. For $\sigma_\Phi\simeq6.5$, this condition tightens to $\rho_x\gtrsim0.98$. Thus, in the phase-wrapped regime, appreciable coherence requires the motion of the two baffles to be extremely correlated.

The exception is exactly $\rho_x=1$. In that case $x_1(t)=x_2(t)$ within the present model and the relative dynamical phase vanishes, so phase wrapping cannot decorrelate the two contributions. In the strongly wrapped limit, where the sine and cosine spectra become approximately equal, Eq.~\eqref{eq:Sbs_decomposition} gives
\begin{equation}
    \mathcal D_{\rm bs}
    \longrightarrow
    \frac{
    2\epsilon_1\epsilon_2
    \left|
    \cos(\phi_1-\phi_2)
    \right|
    }{
    \epsilon_1^2+\epsilon_2^2
    },
    \qquad
    \rho_x=1,
    \label{eq:Dbs_common_limit}
\end{equation}
which depends only on the optical realization. This explains the finite plateau seen in Fig.~\ref{fig:motion_coherence} for perfectly coherent motion. More generally, the broad percentile intervals reflect the distribution of optical amplitudes and phases obtained in Sec.~\ref{sec:coherent_coupling}, as the mechanical coherence determines whether the cross terms survive, while the optical realization determines their magnitude.

\subsection{Equivalent strain noise}
\label{sec:strain_noise}

The matrix formulation above can be inserted directly into the formalism of Ref.~\cite{Andres-Carcasona:2026wbq} to obtain the strain noise, as all correlations between baffles are contained in $\mathbf S_{\rm bs}$. For a perturbation recoupling at the ITM-HR-o plane, the equivalent strain-noise PSD is
\begin{equation}
    \mathcal{S}_h^{\rm (bs)}(f)
    =
    \left(
    \frac{\lambda}{4\pi L}
    \right)^2
    \frac{
    \Tvec{i}^{\dagger}(f)
    \mathbf S_{\rm bs}(f)
    \Tvec{i}(f)
    }{
    \left|
    \Tvec{i}^{\dagger}(f)\mathbf e_p
    \right|^2
    }
    \label{eq:Sh_multi_baffle}
\end{equation}
where $\Tvec{i}$ is the optomechanical transfer factor derived in Ref.~\cite{Andres-Carcasona:2026wbq} and $\mathbf e_p=[0\quad 1]^T$. The coherent and incoherent predictions follow simply by inserting either $\mathbf S_{\rm bs}^{\rm coh}$ or $\mathbf S_{\rm bs}^{\rm inc}$ into Eq.~\eqref{eq:Sh_multi_baffle}. Their difference is
\begin{equation}
    \Delta \mathcal{S}_h^{\rm (bs)}(f)
    =
    \left(
    \frac{\lambda}{4\pi L}
    \right)^2
    \frac{
    \Tvec{i}^{\dagger}
    \Delta\mathbf S_{\rm bs}
    \Tvec{i}
    }{
    \left|
    \Tvec{i}^{\dagger}\mathbf e_p
    \right|^2
    }.
    \label{eq:Delta_Sh}
\end{equation}
Unlike $\mathcal D_{\rm bs}$, Eq.~\eqref{eq:Delta_Sh} retains the sign of the interference after projection through the detector response and therefore directly determines whether coherence increases or decreases the measured noise.

For Advanced LIGO~\cite{LIGOScientific:2014pky}, the response can be simplified further. As derived in Ref.~\cite{Andres-Carcasona:2026wbq} for a resonant sideband extraction, phase reading and no detunnings,
\begin{equation}
    \Tvec{i}^{\dagger}
    \propto
    \begin{pmatrix}
        \mathcal G (\Omega)
        &
        1
    \end{pmatrix},
    \label{eq:Ti_RSE}
\end{equation}
where 
\begin{equation}
    \mathcal{G}(\Omega) = \frac{32\pi P}{\lambda c m \Omega^2}\frac{1-r_ir_s}{1-r_i+r_s-r_ir_s}\, .
\end{equation}

This allows to simplify Eq.~\eqref{eq:Sh_multi_baffle} to
\begin{equation}
    \mathcal{S}_h^{\rm (bs)}(f)
    \simeq
    \left(
    \frac{\lambda}{4\pi L}
    \right)^2
    \left[
        \mathcal G^2 \mathcal{S}_{CC}
        +
        \mathcal{S}_{SS}
        -
        2\mathcal G
        {\rm Re}\left(\mathcal{S}_{CS}\right)
    \right],
    \label{eq:Sh_RSE_multi}
\end{equation}
where $S_{CC}$, $S_{SS}$ and $S_{CS}$ are now the elements of the complete multi-baffle matrix $\mathbf S_{\rm bs}$ and they govern the possible coherence and incoherence addition of the noise. This, together with Eq.~\eqref{eq:Sbs_decomposition}, shows that the incoherent approximation is justified whenever the cross-spectral matrices $\mathbf S_{jk}$ are negligible, even if the optical fields themselves can interfere. Conversely, mechanically coherent motion can preserve the optical cross terms, but nonlinear phase wrapping strongly suppresses them unless the relative baffle motion remains sufficiently small.

\section{Dependence on baffle surface statistics}
\label{sec:surface_statistics}

The calculations of Secs.~\ref{sec:coherent_coupling} and~\ref{sec:motion} were performed using statistically independent white noise surface maps. This provides a convenient realization of a strongly scrambled phase. It is therefore important to determine whether the coherence properties found above are specific to the white-map prescription or remain valid for surfaces with nontrivial spatial correlations.

We address this by replacing the white maps with surfaces generated from a prescribed spatial PSD. The map generation procedure is described in Appendix~\ref{app:psd_maps}. Briefly, an isotropic two-dimensional height spectrum is constructed from
\begin{equation}
    \mathcal{S}_\zeta(f)
    \propto
    \left[
    1+\left(\frac{f}{f_c}\right)^2
    \right]^{-\alpha/2},
    \label{eq:surface_psd_main}
\end{equation}
where $f_c$ determines the characteristic spatial frequency at which the spectrum turns over and $\alpha$ controls its high-frequency slope. Each realization is rescaled to the same surface rms used for the white map calculations before being converted into the effective complex baffle reflectivity. Consequently, the BRDF normalization, total scattered power, baffle geometry, and surface rms are held fixed throughout this study; only the spatial statistics of the phase map are varied. This allows us to isolate the sensitivity of the recoupling calculation to the assumed surface morphology.

\begin{figure*}
    \centering
    \includegraphics[width=1.0\linewidth]{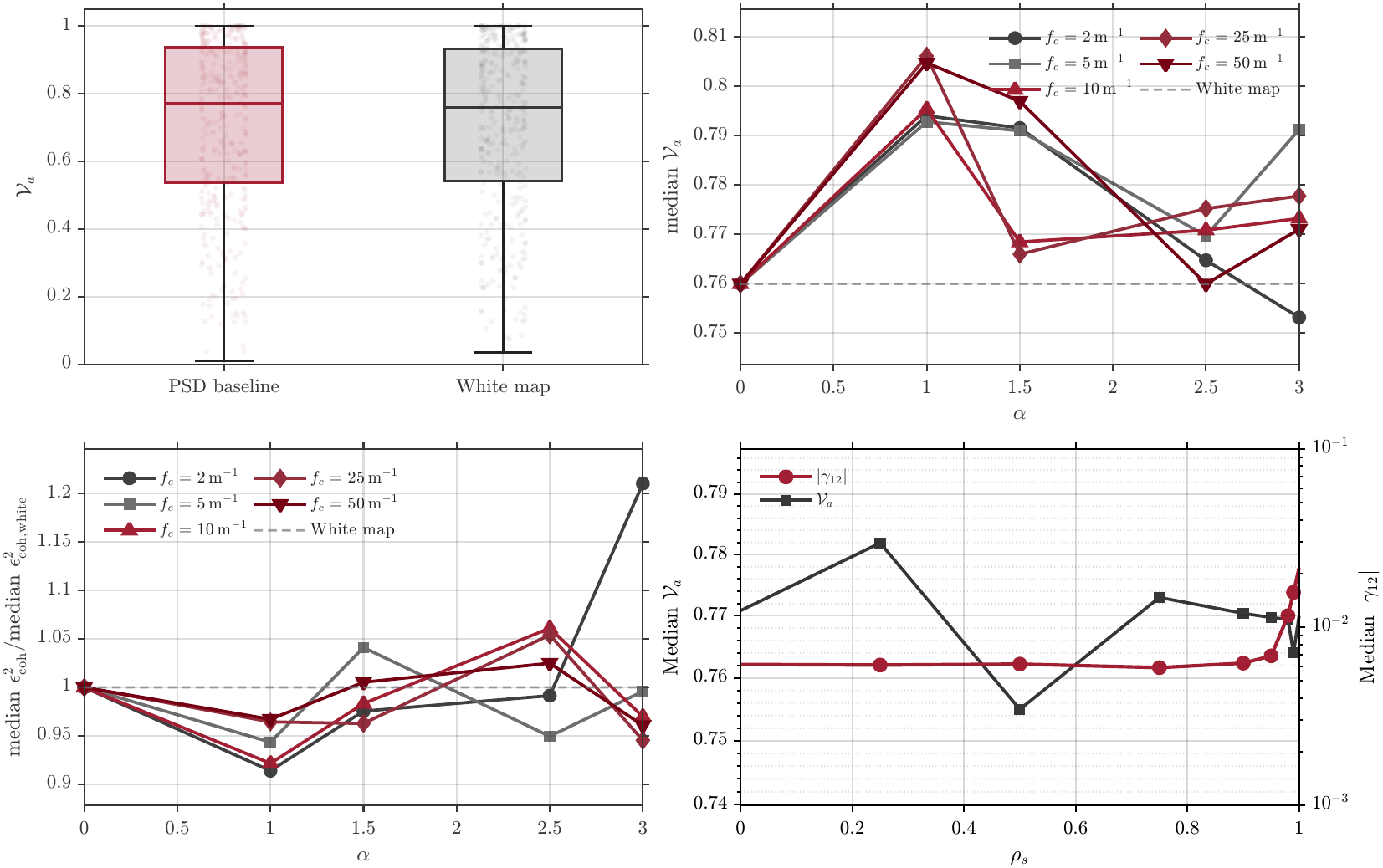}
    \caption{Dependence of the two-baffle optical coupling on the assumed surface statistics for $d_{\rm baff}=100~{\rm m}$. \textit{Top left}: distribution of the modal interference factor $\mathcal V_a$ for the representative PSD model and the white-map reference. \textit{Top right}: median $\mathcal V_a$ as a function of the PSD slope $\alpha$ for different characteristic spatial frequencies $f_c$. \textit{Bottom left}: corresponding median coherent coupling relative to the white-map result. \textit{Bottom right}: dependence of the median spatial coherence $|\gamma_{12}|$ and modal interference factor $\mathcal V_a$ on the shared-surface parameter $\rho_s$.}
    \label{fig:surface_statistics}
\end{figure*}

We consider the two-baffle configuration with $d_{\rm baff}=100~{\rm m}$ and generate $1000$ independent realizations for each surface model. We scan $\alpha$ and $f_c$ over the ranges shown in Fig.~\ref{fig:surface_statistics}, using
\begin{equation}
    (\alpha,f_c)
    =
    (2.5,10~{\rm m}^{-1})
\end{equation}
as a representative PSD baseline. We additionally allow the two baffles to share a fraction of their underlying surface realization, parametrized by $\rho_s$, as described in Appendix~\ref{app:psd_maps}. The limits $\rho_s=0$ and $\rho_s=1$ correspond respectively to statistically independent surfaces and to the same underlying height realization.

The direct comparison in the upper-left panel of Fig.~\ref{fig:surface_statistics} shows that the representative PSD model produces essentially the same distribution of $\mathcal V_a$ as the white map prescription. This result is not peculiar to the chosen baseline. Across the broader $(\alpha,f_c)$ scan shown in the upper-right panel, the median $\mathcal V_a$ remains close to the white-map value, with variations of only a few percent over most of the parameter space and deviations of at most approximately $6\%$ for the most extreme cases considered. The potential importance of modal interference is therefore remarkably insensitive to the detailed spatial spectrum of the baffle surface.

The coherent coupling shows a somewhat stronger dependence on the assumed surface statistics. The lower-left panel of Fig.~\ref{fig:surface_statistics} shows the median $\epsilon_{\rm coh}^2$ normalized to the corresponding white map result. Most configurations remain within approximately $10\%$ of the reference value, while the largest deviation reaches about $20\%$ for the most extreme combination of $\alpha$ and $f_c$. These variations reflect changes in both the individual modal amplitudes and their relative phase. Nevertheless, they remain modest compared with the realization-to-realization spread, while the modal interference factor $\mathcal V_a$ itself varies only weakly across the same parameter space. The detailed surface spectrum can therefore modify the precise coherent recoupling obtained for a given configuration without qualitatively changing the importance of inter-baffle interference.

The effect of correlations between the physical surface maps provides a complementary test. As shown in the lower-right panel of Fig.~\ref{fig:surface_statistics}, the spatial coherence $|\gamma_{12}|$ remains at the $\sim10^{-2}$ level for most values of $\rho_s$, but increases appreciably as the two surfaces approach the same realization. In contrast, $\mathcal V_a$ remains close to $\simeq0.74$--$0.78$ throughout the scan. Thus, even when the complete returning speckle fields become more spatially correlated, the relative strengths of their projections onto the circulating cavity mode change very little. This reinforces the distinction introduced in Sec.~\ref{sec:coherent_coupling}: $|\gamma_{12}|$ characterizes the overlap of the complete scattered fields, whereas $\mathcal V_a$ determines the maximum interference that can occur between the scalar amplitudes recoupled into the cavity mode.

%We also tested the effect of introducing a localized excess in the surface PSD at a selected spatial frequency, as described in Appendix~\ref{app:psd_maps}. Over the range of amplitudes considered, the resulting changes in both $\mathcal V_a$ and $\epsilon_{\rm inc}^2$ remained small compared with the intrinsic realization-to-realization spread and showed no systematic enhancement of the optical coherence.

These results indicate that the conclusions of Sec.~\ref{sec:coherent_coupling} are not an artifact of the white-noise surface prescription. At fixed BRDF and surface rms, realistic changes in the spatial statistics can modify the precise recoupling coefficient at the tens-of-percent level in extreme cases, but the modal interference factor is considerably more robust. In particular, increasing the similarity of the physical surface maps can enhance the spatial coherence of the returning speckle fields without producing a comparable increase in their ability to interfere after projection onto the cavity mode.

\section{Application to Advanced LIGO}
\label{sec:aligo}

The previous sections show that two distinct forms of coherence are required for scattered light from different baffles to contribute coherently to the detector noise. The motion of the scattering surfaces must first preserve non-negligible cross spectra after the nonlinear phase modulation, while the optical fields recoupled from those surfaces must have relative phases that allow the surviving cross terms to add constructively. 

We now test these components using the beamtube shaker experiment performed around baffle MX107 in the Advanced LIGO Livingston X arm~\cite{Chick:2026qmp}. The experiment provides measured baffle motion and a clear associated feature in differential arm motion (DARM), while the conventional incoherent scattered light calculation underpredicts its amplitude. It therefore provides a direct opportunity to ask whether inter-baffle coherence could account for the discrepancy. The main results of Ref.~\cite{Chick:2026qmp}, which are added incoherently, point to a factor $\sim 5$ discrepancy between the predicted backscatter noise and the measured one.

\subsection{Construction of the MX107 scattered-light model}
\label{sec:MX107_ingredients}

There are $213$ physical baffles in the X arm. Each baffle can be illuminated by light scattered from either test mass and therefore contributes through two optical paths, which we denote by $s=\pm$. For $x$ increasing from the ITM toward the ETM, $+$ denotes the path initially propagating from the ITM and $-$ the path initially propagating from the ETM. We write the contribution of path $(i,s)$ to the recoupled field as
\begin{equation}
    \delta a_{i,s}(t)
    =
    \epsilon_{i,s}
    \exp\left\{
    i\left[
    \phi_{i,s}
    +
    s\frac{4\pi}{\lambda}x_i(t)
    \right]
    \right\}.
    \label{eq:MX107_field_decomposition}
\end{equation}
The three quantities entering Eq.~\eqref{eq:MX107_field_decomposition} have different origins and are treated separately in the calculation.

The displacement $x_i(t)$ is the physical longitudinal motion of baffle $i$. The shaker experiment measures this motion at five longitudinal stations along the beamtube. We reconstruct the motion of the complete baffle train by linearly interpolating the calibrated time series between these stations, following the prescription used in the experimental analysis~\cite{Chick:2026qmp}. The same physical displacement drives both optical directions, with the opposite signs appearing explicitly in Eq.~\eqref{eq:MX107_field_decomposition}. Alternative reconstructions of the sparsely sampled motion are considered in Appendix~\ref{app:MX107_motion_reconstruction} and change the final prediction by only about $20\%$ at most.

The quantities $\epsilon_{i,s}$ and $\phi_{i,s}$ instead describe the static optical coupling of each scattering path. Importantly, $\phi_{i,s}$ is not the phase of the optical field at the baffle surface. It is the phase of the scalar modal amplitude after the complete scattering path has been propagated back through the arm and projected onto the circulating cavity mode. Symbolically,
\begin{equation}
    a_{i,s}
    =
    \epsilon_{i,s}e^{i\phi_{i,s}}
    \propto
    \left\langle
    E_{\rm cav},
    E_{s,i}
    \right\rangle ,
    \label{eq:MX107_modal_phase}
\end{equation}
where the two fields are evaluated at a common reference plane and with the same propagation direction. The static phase therefore contains propagation phases, the phase structure of the field scattered by the test mass, the microscopic baffle-scattering realization, the subsequent reflections from the arm optics, and the final modal projection. It is this recombined modal phase, rather than a local surface phase, that determines the sign of the interference between different baffles.

In principle both $\epsilon_{i,s}$ and $\phi_{i,s}$ could be obtained by explicitly generating a surface realization for every baffle and propagating every complex scattered field through the complete optical system, as done for the one- and two-baffle calculations of Sec.~\ref{sec:coupling}. However, this is not numerically feasible for the full aLIGO beamtube with the present FFT propagation. The relevant paths combine large scattering angles with propagation distances ranging from metres to kilometres, and the transverse field cannot be resolved simultaneously over all $213$ baffle planes. As discussed in Appendix~\ref{app:MX107_modal_uncertainty}, we can only solve the coupling magnitude reliably. We therefore adopt a hybrid description in which the coupling magnitudes are obtained by the optical calculation, while the unresolved static modal phases are treated statistically. 

For the magnitude, we use the aLIGO SIS model with the measured ITM04 and ETM08 maps~\cite{Brown_LIGOmaps} corresponding to the Livingston X arm, $\BRDFb=0.04~{\rm sr}^{-1}$, the measured transverse beam offset, and the physical baffle positions~\cite{Chick:2026qmp}. The Thorne--Flanagan quantities~\cite{Thorne89,Flanagan94,Flanagan95,FlanaganThorne95_Diff} are calculated independently for the two propagation directions and define
\begin{equation}
    \epsilon_{i,\pm,K}^2
    =
    \lambda^2\BRDFb K_{i,\pm},\quad K \equiv \frac{1}{z_b^2}\left( \frac{\td \mathcal{P}}{\td \Omega_{\rm ms}}\right)^2 \delta \Omega_{\rm ms}
    \label{eq:MX107_K}
\end{equation}
The dependence of this baseline on the test mass surface map is quantified in Appendix~\ref{app:MX107_mirror_maps}, to understand the effect that changing this quantity has on the final noise estimation.

The $K_i$ prescription fixes a characteristic coupling scale, but the one-baffle calculations of Sec.~\ref{sec:single_baffle} show that the actual modal overlap fluctuates substantially with the unresolved surface realization. We therefore write
\begin{equation}
    \epsilon_{i,\pm}^2
    =
    q_i\,\epsilon_{i,\pm,K}^2,
    \label{eq:MX107_stochastic_epsilon}
\end{equation}
where $q_i$ is sampled from the empirical single baffle Monte Carlo distribution
\begin{equation}
    q_i
    =
    \frac{
    \epsilon_{i}^2
    }{
    {\rm mode}\!\left(\epsilon^2\right)
    } .
    \label{eq:MX107_q_main}
\end{equation}
The reference distribution contains $5000$ explicit surface realizations and has median $q_{50}=0.748$ and a $5$--$95\%$ interval $0.050$--$3.230$. We use the same $q_i$ for the $+$ and $-$ paths of a given physical baffle, since both correspond to the same unresolved scattering surface, while different physical baffles are sampled independently. Appendix~\ref{app:MX107_modal_uncertainty} shows that the shape of this normalized distribution is stable when the baffle position, propagation direction, BRDF of the baffle and test mass surface maps are varied. The empirical distribution can therefore be used as an uncertainty on the modal coupling magnitude without assigning a spurious complex phase to an unresolved optical field.

\subsection{Statistical model for the unresolved optical phase}
\label{sec:MX107_phase_model}

After Eqs.~\eqref{eq:MX107_K}--\eqref{eq:MX107_stochastic_epsilon}, the only part of the complex coupling that remains unconstrained is the static phase $\phi_{i,s}$. In the absence of any assumed coherence, there is no preferred value of this microscopic phase. We therefore take
\begin{equation}
    \phi_{i,s}
    \sim
    \mathcal{U}(0,2\pi)
    \label{eq:MX107_uniform_phase}
\end{equation}
independently for each optical path. This is the natural phase-marginalized limit introduced in Sec.~\ref{sec:coherent_coupling}: each individual complex amplitude has a uniformly distributed orientation in the optical quadrature plane, while its magnitude is fixed by Eq.~\eqref{eq:MX107_stochastic_epsilon}. 

The independent phase model provides a particularly direct test of whether mechanical coherence alone can explain the MX107 feature. Even when the measured $x_i(t)$ are strongly correlated, the corresponding inter-baffle terms are multiplied by independently oriented static complex amplitudes. Their signs therefore fluctuate from path to path and no systematic constructive enhancement is expected. Conversely, correlating $\phi_{i,s}$ does not by itself create coherent noise if the mechanical cross terms vanish, as shown by Eq.~\eqref{eq:Sbs_decomposition}. The MX107 calculation thus tests the combination of the measured mechanical coherence with different hypotheses for the otherwise unknown optical phase structure.

To probe the effect of large-scale correlations between the otherwise unknown optical phases, we adopt a representative phenomenological model with longitudinal correlation scale $\ell_\phi$ 
\begin{equation}
    \left\langle
    e^{i[\phi(z)-\phi(z')]}
    \right\rangle
    =
    \exp\left[
    -\frac{|z-z'|}{\ell_\phi}
    \right].
    \label{eq:MX107_phase_corr}
\end{equation}
Each individual phase remains marginally uniform on $[0,2\pi)$ and $\ell_\phi$ controls only the relative phase between different baffles. The exponential form is not intended as a physical model for the origin of the phase correlations, but provides a simple interpolation between independent and globally correlated phases. We implement Eq.~\eqref{eq:MX107_phase_corr} as a wrapped random walk along the ordered baffle positions. Starting from
\begin{equation}
    \phi_1\sim{\mathcal{U}}(0,2\pi),
\end{equation}
the phase of the next baffle is generated according to
\begin{equation}
    \phi_{i+1}
    =
    \phi_i+\delta\phi_i
    \, ({\rm mod}\ 2\pi),
    \quad
    \delta\phi_i
    \sim
    \mathcal N
    \left(
    0,
    \frac{2(z_{i+1}-z_i)}{\ell_\phi}
    \right).
    \label{eq:MX107_phase_walk}
\end{equation}
Because $\langle e^{i\delta\phi_i}\rangle=\exp[-(z_{i+1}-z_i)/\ell_\phi]$, successive increments reproduce Eq.~\eqref{eq:MX107_phase_corr} for arbitrary pairs of baffles. This construction has the useful limits that $\ell_\phi\rightarrow0$ recovers independent uniform phases, whereas $\ell_\phi\rightarrow\infty$ makes all baffles share a single uniformly distributed global phase.

The phase relation between the two propagation directions of the same physical baffle is also unknown. We therefore evaluate two prescriptions. In the first, labeled ``common phase for both directions'', one correlated phase field is generated and
\begin{equation}
    \phi_{i,+}=\phi_{i,-}.
    \label{eq:MX107_shared_directions}
\end{equation}
In the second, labeled ``independent phases between directions'', two independent realizations of the process in Eq.~\eqref{eq:MX107_phase_walk} are generated, one for each direction, with the same value of $\ell_\phi$. Thus, the latter model can have long-range correlations among the $+$ paths and independently among the $-$ paths without imposing any phase relation between the two counter-propagating contributions of one baffle. The small difference between these prescriptions will itself provide a useful diagnostic of which phase correlations matter for the measured feature.

For every Monte Carlo realization we consequently draw the modal factors $q_i$ and the static phase field independently, construct the amplitudes
\begin{equation}
    a_{i,\pm}
    =
    \epsilon_{i,\pm,K}
    \sqrt{q_i}\,
    e^{i\phi_{i,\pm}},
    \label{eq:MX107_full_amplitude}
\end{equation}
and combine them with the same measured nonlinear mechanical time series. The resulting strain is evaluated using Eq.~\eqref{eq:Sh_RSE_multi}. The ensemble therefore represents uncertainty in the unresolved optical coupling, while the mechanical excitation itself is fixed by the experiment.

\subsection{Coherent explanation of the MX107 feature}
\label{sec:MX107_results}

The measured DARM spectra give a $32$--$36~{\rm Hz}$ rms of $2.78\times10^{-23}$ during the injection and $1.89\times10^{-23}$ for the provided background segment~\cite{Chick:2026qmp}. We use the difference in band powers to define a nominal estimate of the component associated with the shaker, which is
\begin{equation}
    h_{\rm sh}
    =
    \left[
    \left(h_{\rm inj}^{32-36}\right)^2
    -
    \left(h_{\rm bg}^{32-36}\right)^2
    \right]^{1/2}
    =
    2.04\times10^{-23}.
    \label{eq:MX107_shaker}
\end{equation}
The phase averaged incoherent calculation gives instead a median
\begin{equation}
    h_{\rm inc}
    =
    4.03\times10^{-24},
\end{equation}
with a $5$--$95\%$ interval $(3.52$--$4.58)\times10^{-24}$. The measured component is therefore larger by
\begin{equation}
    \frac{h_{\rm sh}}{h_{\rm inc}}
    \simeq
    5.1,
    \label{eq:MX107_missing_factor}
\end{equation}
 consistent with the discrepancy found in the original shaker test analysis~\cite{Chick:2026qmp}.

\begin{figure*}[htbp]
    \centering
    \includegraphics[width=1.0\linewidth]{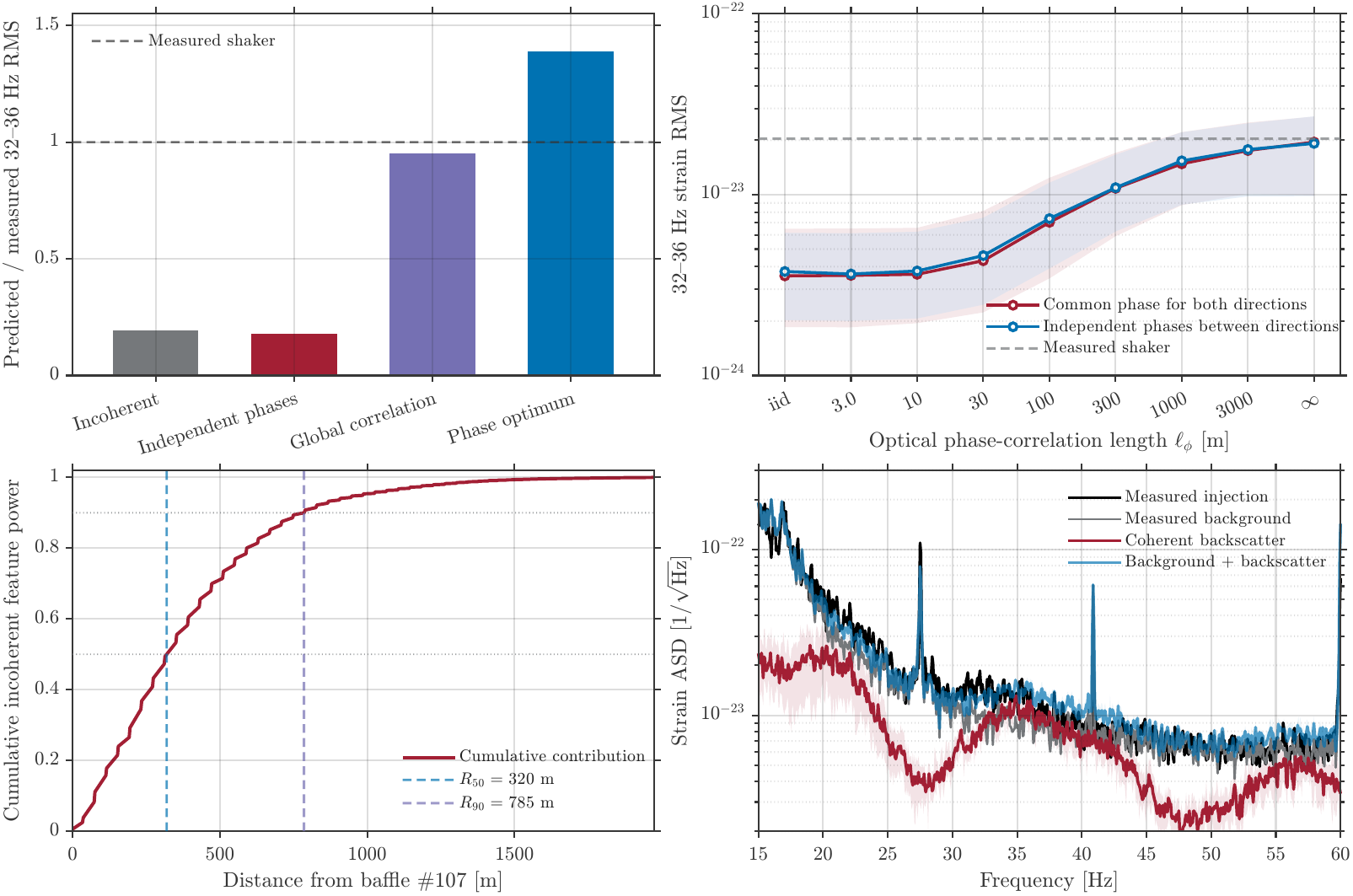}
    \caption{Coherence results for the MX107 shaker measurement. \textit{Top left}: $32$--$36~{\rm Hz}$ rms prediction relative to the measured shaker component. \textit{Top right}: predicted $32$--$36~{\rm Hz}$ rms stray light noise as a function of the longitudinal optical phase-correlation length $\ell_\phi$. Shaded regions denote the $5$--$95\%$ interval. \textit{Bottom left}: cumulative phase averaged contribution to the MX107 feature as a function of distance from baffle \#107. \textit{Bottom right}: measured injection and provided background spectra together with the coherent backscatter prediction for $\ell_\phi=1~{\rm km}$.}
    \label{fig:MX107_final}
\end{figure*}

Figure~\ref{fig:MX107_final} summarizes which components can supply this enhancement. The upper-left panel first compares the relevant limiting cases directly with the measured shaker amplitude. Allowing the empirical $q_i$ uncertainty while adding the baffles incoherently produces only about $20\%$ of the measured amplitude. Retaining all mechanical cross terms but assigning independent static phases according to Eq.~\eqref{eq:MX107_uniform_phase} produces essentially the same result. This shows that the substantial mechanical coherence contained in the shaker data is not, by itself, sufficient to explain the feature as without organization of the optical phases, the available cross terms do not on average add coherently over the baffle train.

The situation changes in the globally correlated optical limit. When the phases are correlated over the complete relevant baffle population, the median prediction rises to approximately the measured shaker amplitude. As an independent capacity test, we also optimize one static phase per physical baffle while keeping the coupling magnitudes and measured mechanics fixed. The resulting median $32$--$36~{\rm Hz}$ amplitude is $2.83\times10^{-23}$, approximately $1.4$ times the measured shaker component. The measurement therefore does not exceed the maximum coherent response available from the calculated optical couplings and the measured motion. Coherence has sufficient mathematical capacity to explain the discrepancy.

The upper-right panel of Fig.~\ref{fig:MX107_final} determines how rapidly this coherent capacity disappears as the optical phase becomes less correlated. The independent phase limit remains close to the incoherent prediction. Correlation lengths below approximately $100~{\rm m}$ produce only a modest enhancement, and for $\ell_\phi=300~{\rm m}$ the probability of reaching the measured shaker amplitude remains of order $1\%$. The measurement first enters the $5$--$95\%$ range of the ensemble at $\ell_\phi\simeq1~{\rm km}$. Thus, within this representative correlation model, the result indicates that phase organization must extend across a substantial fraction of the full scattering region, rather than identifying \(1\,\mathrm{km}\) as a unique physical correlation length. At this scale approximately $13\%$ of the phase realizations reach or exceed the measured value. The probability increases to approximately $30\%$--$35\%$ for $\ell_\phi=3~{\rm km}$ and to approximately $45\%$ in the globally correlated limit under this correlation model. The similarity of the two curves shows that the important requirement is the correlation of the phase between spatially separated baffles. Whether the two directions of each individual baffle share exactly the same static phase is comparatively unimportant.

The lower-left panel explains why the required kilometre scale emerges. We rank the baffles using their phase-averaged contribution to the $32$--$36~{\rm Hz}$ feature and accumulate this contribution as a function of distance from MX107. Half of the incoherent feature power is produced within approximately $R_{50}=320~{\rm m}$ of baffle \#107 and $90\%$ within $R_{90}=785~{\rm m}$. The value $\ell_\phi\sim1~{\rm km}$ at which the coherent ensemble first becomes compatible with the measurement is therefore comparable to the full spatial extent of the baffles that materially contribute to the feature. For the model of Eq.~\eqref{eq:MX107_phase_corr}, a $1~{\rm km}$ correlation length still corresponds to a complex-phase correlation $\exp(-R_{90}/\ell_\phi)\simeq0.46$ across this region. The coherence required by the data is consequently not a local correlation between a few neighboring baffles, but an organization of the recombined modal phases across essentially the complete relevant scattering region.

This requirement is different from the mechanical coherence length. The measured shaker excitation already supplies correlated motion over the relevant region, and these correlations are included directly through $x_i(t)$. The role of $\ell_\phi$ is instead to determine whether the optical coefficients multiplying those mechanically correlated contributions have sufficiently similar static phases to exploit the available cross terms. The analysis therefore identifies the optical phase, rather than the mechanical motion, as the limiting ingredient in a coherent explanation of the MX107 feature.

Finally, the lower-right panel compares the strain noise measured and the coherent backscatter calculation. We use the independent direction model with $\ell_\phi=1~{\rm km}$. The same $q_i$ and static phases are then retained across the complete spectrum. Outside the conditioning band of $32$--$36$~Hz, the median ratio of the quadrature sum of the provided background and predicted backscatter to the measured injection spectrum is $1.06$, with a $90$th percentile of $1.36$. Thus, phase realizations capable of producing the MX107 feature do not automatically generate a gross broadband inconsistency elsewhere.

The MX107 experiment therefore separates two statements that would otherwise be easy to conflate. First, coherent baffle backscattering is capable of producing the observed response: the measured mechanics contain the required cross correlations and the calculated optical couplings provide sufficient coherent amplitude. Second, reproducing the measurement statistically requires the otherwise unknown static modal phases to remain correlated over distances of order a kilometre. These phases correspond to complete recombined scattering paths and are sensitive to microscopic surface structure and to sub-wavelength changes in optical path length. Although the present analysis cannot exclude such an organization of the optical phases, we know of no physical mechanism that would generically phase-lock independently rough baffles over kilometre scales. The MX107 result is therefore compatible with a coherent origin of the excess, but does not provide evidence that such long-range optical coherence is actually present.

\section{Conclusions}

In this work we have investigated whether coherence between the light backscattered from different beamtube baffles can significantly modify the scattered-light noise of ground-based gravitational wave detectors. At the optical level, the answer is subtle. Fields returning from different baffles can interfere strongly after projection onto the circulating cavity mode, even when the complete speckle fields have very little spatial overlap. For an individual realization this interference can substantially enhance or suppress the recoupled power and broaden the tails of its distribution. However, when the microscopic relative phases are unconstrained, the phase averaged coherent coupling reduces to the conventional incoherent result. Optical coherence therefore introduces primarily an additional realization dependent variance rather than a systematic enhancement of the expected coupling.

The same distinction becomes even more restrictive once the motion of the baffles is included. We have generalized the current scattered light formalism to retain the complete cross-spectral matrix between different scattering surfaces. In this formulation the usual incoherent treatment follows directly when the inter-baffle cross spectra vanish. Mechanically correlated motion can preserve these cross terms, but nonlinear phase wrapping rapidly suppresses their coherence once the differential motion produces an appreciable relative phase. Therefore neither optical nor mechanical coherence alone is sufficient and both the dynamical correlations and the relative optical phases must remain organized simultaneously.

We tested the robustness of these conclusions against the principal modeling assumptions. The single baffle calculation reproduces the characteristic coupling scale predicted by the Thorne--Flanagan~\cite{Thorne89, Flanagan94,Flanagan95,FlanaganThorne95_Diff} estimate while revealing the large realization-to-realization spread hidden by a single analytical coupling factor as first studied by Day~\cite{Day2013}. Replacing white noise baffle maps by surfaces with nontrivial PSDs, varying their spectral parameters, and correlating the underlying surfaces changes the detailed coupling but leaves the main conclusions about modal interference essentially unchanged. Measurements of a LIGO baffle sample provide an empirical basis for the surface-statistics range explored. For the full aLIGO application we additionally varied the test-mass map, the reconstruction of the sparsely measured baffle motion, and the empirical distribution used to represent unresolved modal coupling. These tests change the quantitative prediction, in some cases appreciably, but do not alter the qualitative coherence requirements.

The MX107 shaker experiment~\cite{Chick:2026qmp} provides the most direct test of these ideas. The conventional incoherent calculation remains approximately a factor of five below the measured amplitude, and retaining the observed mechanical correlations while assigning independent optical phases does not remove this discrepancy. The calculated couplings nevertheless contain enough coherent amplitude to reproduce the measurement if the static modal phases are suitably organized. Within the statistical phase model considered here, compatibility with the measured feature first requires correlations extending over distances of order $1~{\rm km}$, comparable to the full region of the baffle train that materially contributes to the signal. Phase realizations capable of reproducing the feature also remain broadly compatible with the measured spectrum outside the conditioning band. Coherent baffle backscattering can therefore explain the MX107 excess in principle, but doing so requires long-range correlation of the recombined optical phases rather than mechanical coherence alone.

The main limitation is that these static modal phases cannot presently be calculated reliably for every baffle in the complete interferometer. The MX107 phase correlation study should therefore be interpreted as determining what optical coherence would be required by the measurement, rather than predicting that such organization exists. The available data do not exclude kilometre-scale phase correlations, but we know of no physical mechanism that would generically phase-lock the recombined fields from independently rough baffles over such distances. Taken together, our results therefore support the incoherent treatment as the appropriate baseline for baffle scattered-light noise budgets, while identifying coherent interference as a potentially important source of realization dependent excursions and a hypothesis that can be tested when sufficiently detailed optical and mechanical information is available.

\begin{acknowledgments}
This research has been supported by the National Science Foundation (NSF) awards PHY-2309064, PHY-2308793 and PHY-2308794. This document has received a LIGO DCC number of LIGO-P2600620. This material is based upon work supported by NSF’s LIGO Laboratory which is a major facility fully funded by the National Science Foundation. LIGO was constructed by the California Institute of Technology and Massachusetts Institute of Technology with funding from the National Science Foundation, and operates under Cooperative Agreement PHY1764464. Advanced LIGO was built under grant No. PHY-0823459. 
\end{acknowledgments}

\bibliography{ref}

\appendix 

\section{Baffle surface characterization and effective maps}
\label{app:baffle_maps}

The physical scattered power in the calculations of Sec.~\ref{sec:coupling} is fixed by the BRDF normalization described in Sec.~\ref{sec:single_baffle}. The effective surface maps therefore determine only the spatial phase structure of the returned field. In this Appendix we first characterize the surface statistics of a representative LIGO beamtube baffle using stylus profilometry and use the resulting measurement to motivate the baseline parameters adopted in Sec.~\ref{sec:surface_statistics}. We then describe the construction of the white-noise and PSD-generated maps used in the optical simulations.

\subsection{Profilometric characterization}
\label{app:surface_measurement}

A section of a LIGO beamtube baffle was characterized using a Mitutoyo Surftest SJ-210 stylus profilometer. Ten primary surface profiles were acquired at different locations over the baffle stainless steel surface. The measurements were performed using the ISO 1997 primary profile prescription with a Gaussian filter, five sampling lengths of $L_p=0.1~{\rm in}$, and $\lambda_s=320~\mu{\rm in}$. Each resulting profile has a total length of approximately $12.5~{\rm mm}$ and a sampling interval of $1.50~\mu{\rm m}$.

\begin{figure*}
    \centering
    \includegraphics[width=1.0\linewidth]{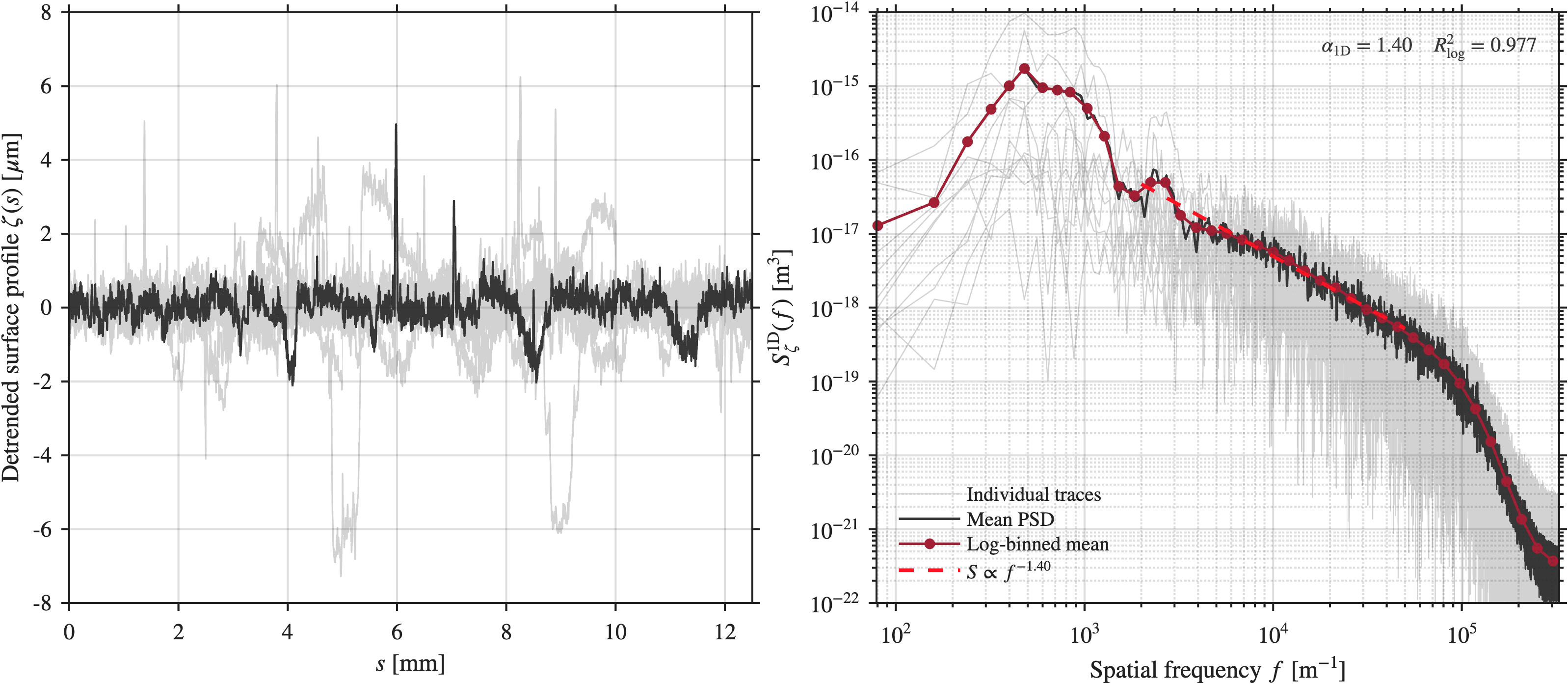}
    \caption{Profilometric characterization of an Advanced LIGO beamtube baffle sample. \textit{Left}: ten measured primary surface profiles after removal of piston and linear tilt. \textit{Right}: corresponding one-dimensional surface PSDs. The black curve denotes the ensemble-averaged PSD, red points its logarithmically binned representation, and the dashed curve the power-law fit of Eq.~\eqref{eq:measured_1d_psd}.}
    \label{fig:baffle_surface_measurement}
\end{figure*}

We denote the measured surface elevation along the scan coordinate by $\zeta(s)$. Piston and linear tilt are removed independently from each profile before computing its one dimensional spatial power spectral density $S_\zeta^{\rm 1D}(f)$. The measured profiles and corresponding PSDs are shown in Fig.~\ref{fig:baffle_surface_measurement}. The individual spectra exhibit appreciable realization-to-realization variation, as expected from the visibly nonuniform surface structure, but show a common power-law behavior over a broad range of spatial frequencies. Fitting the logarithmically binned ensemble average spectrum over $2\times10^3<f<5\times10^4~{\rm m}^{-1}$ gives
\begin{equation}
    \mathcal{S}_\zeta^{\rm 1D}(f)
    =
    S_0
    \left(
    \frac{f}{f_0}
    \right)^{-\alpha_{\rm 1D}},
    \label{eq:measured_1d_psd}
\end{equation}
with
\begin{equation}
    \alpha_{\rm 1D}=1.40,
    \qquad
    S_0=4.96\times10^{-18}~{\rm m}^3,
    \qquad
    f_0=10^4~{\rm m}^{-1}.
    \label{eq:measured_1d_fit}
\end{equation}
The fit gives $R_{\log}^2=0.98$, indicating that a power law provides a good description of the resolved intermediate-frequency spectrum. The roll-off at the highest spatial frequencies is not included in the fit, since it occurs close to the spatial scale associated with the instrumental $\lambda_s$ filtering.

The surface maps used in the simulations are two dimensional, whereas the profilometer measures one-dimensional traces. Assuming statistically isotropic surface structure, the two spectra are related by
\begin{equation}
    \mathcal{S}_\zeta^{\rm 1D}(f_x)
    =
    \int_{-\infty}^{+\infty}
    \mathcal{S}_\zeta^{\rm 2D}
    \left(
    \sqrt{f_x^2+f_y^2}
    \right)
    \td f_y .
    \label{eq:1d_2d_psd_relation}
\end{equation}
For an asymptotic two-dimensional power law $\mathcal{S}_\zeta^{\rm 2D}(f)\propto f^{-\alpha}$, Eq.~\eqref{eq:1d_2d_psd_relation} implies
\begin{equation}
    \mathcal{S}_\zeta^{\rm 1D}(f)\propto f^{-(\alpha-1)}.
\end{equation}
The measured slope therefore corresponds to
\begin{equation}
    \alpha
    =
    \alpha_{\rm 1D}+1
    \approx
    2.5,
    \label{eq:measured_alpha_2d}
\end{equation}
which we adopt as the reference spectral index for the PSD generated maps of Sec.~\ref{sec:surface_statistics}.

The measurement does not determine the low frequency turnover of the surface spectrum. The finite profile length gives a fundamental spatial frequency spacing of about
\begin{equation}
    \Delta f
    \simeq
    \frac{1}{12.5~{\rm mm}}
    \simeq
    80~{\rm m}^{-1}.
    \label{eq:profilometer_fmin}
\end{equation}
The characteristic frequencies $f_c=2$--$50~{\rm m}^{-1}$ considered in Sec.~\ref{sec:surface_statistics} all lie below this directly resolved range. The available profilometric data therefore constrain the high frequency slope but cannot establish the position of a low frequency turnover. Rather than assigning a measured value to $f_c$, we consequently scan this range to determine whether the unresolved large-scale surface correlations can materially affect the predicted optical coherence and recoupling.

The measured profiles also provide an empirical check of the surface amplitude adopted in the effective maps. After removal of piston and tilt, the median rms surface variation across the ten traces is approximately $0.54~\mu{\rm m}$. For $\lambda=1064~{\rm nm}$, the normalization used throughout the simulations,
\begin{equation}
    \zeta_{\rm rms}
    =
    1.5\frac{\lambda}{\pi},
    \label{eq:surface_rms_reference}
\end{equation}
corresponds to $\zeta_{\rm rms}\simeq0.51~\mu{\rm m}$. The profilometer and numerical maps probe different spatial frequency ranges, so the measurement should not be interpreted as uniquely determining the effective map normalization. Nevertheless, the measured sub-micron surface variations provide direct empirical support for the roughness scale adopted in the simulations.

\subsection{White noise surface maps}
\label{app:white_maps}

A surface height realization $\zeta(\mathbf r)$ is converted into the unit modulus effective reflectivity
\begin{equation}
    \rho_b(\mathbf r)
    =
    \exp\left[
    -i\frac{4\pi}{\lambda}\zeta(\mathbf r)
    \right],
    \qquad
    \mathbf r\in\mathcal A_b,
    \label{eq:rho_height}
\end{equation}
with $\rho_b=0$ outside the baffle. The factor $4\pi/\lambda$ corresponds to an effective reflection map in the transverse plane. Since the microscopic scattering phase at the oblique baffle surface is not resolved by the FFT model, we do not impose an additional deterministic projection factor associated with the $55^\circ$ orientation. The measured BRDF fixes the scattered power normalization, while the effective map represents the unresolved microscopic phase structure.

Following Ref.~\cite{Day2013}, white noise maps are generated from independent Gaussian samples with a flat spatial PSD. A two-dimensional random field $w(\mathbf r)$ is drawn from a zero-mean, unit-variance normal distribution and restricted to $\mathcal A_b$, and is assigned to the height, i.e. $\zeta(\mathbf{r})=w(\mathbf{r})$. Its piston is removed and the resulting surface is rescaled to $\zeta_{\rm rms}$. As discussed above, this value is consistent with the characteristic surface variation measured on the baffle sample, while remaining large enough to strongly scramble the specular component. Different Monte Carlo realizations correspond solely to different draws of $w(\mathbf r)$.

\subsection{PSD generated surface maps}
\label{app:psd_maps}

To investigate the dependence on the spatial statistics of the baffle surface, we additionally generate two-dimensional random height maps from an isotropic radial PSD,
\begin{equation}
    \mathcal{S}_\zeta^{\rm 2D}(f)
    \propto
    \left[
    1+\left(\frac{f}{f_c}\right)^2
    \right]^{-\alpha/2},
    \qquad
    f=\sqrt{f_x^2+f_y^2},
    \label{eq:surface_psd}
\end{equation}
where $f_c$ sets the characteristic spatial frequency of the turnover and $\alpha$ determines the asymptotic high-frequency slope. The reference value $\alpha=2.5$ is motivated by the profilometric measurement of Sec.~\ref{app:surface_measurement}. In contrast, the available data do not resolve the spatial-frequency range in which the assumed turnover occurs, motivating the scan over $f_c$ used in Sec.~\ref{sec:surface_statistics}.

A white Gaussian field $w(\mathbf r)$ is transformed to Fourier space and filtered according to
\begin{equation}
    \zeta(\mathbf r)
    =
    \mathcal F^{-1}
    \left[
    \sqrt{\mathcal{S}_\zeta^{\rm 2D}(f)}
    \,
    \mathcal F[w(\mathbf r)]
    \right].
    \label{eq:psd_map_generation}
\end{equation}
The piston is subsequently removed over $\mathcal A_b$ and the surface is rescaled to the same $\zeta_{\rm rms}$ used for the white noise maps before applying Eq.~\eqref{eq:rho_height}. The limit $\alpha=0$ corresponds to a white PSD.

For two baffles, correlations between their underlying surface realizations are introduced through
\begin{align}
    \zeta_1
    &=
    \sqrt{\rho_s}\,\zeta_{\rm c}
    +
    \sqrt{1-\rho_s}\,\zeta_{1,\rm ind},
    \\
    \zeta_2
    &=
    \sqrt{\rho_s}\,\zeta_{\rm c}
    +
    \sqrt{1-\rho_s}\,\zeta_{2,\rm ind},
    \label{eq:surface_correlation}
\end{align}
where $\zeta_{\rm c}$, $\zeta_{1,\rm ind}$, and $\zeta_{2,\rm ind}$ are independent realizations of the same PSD. Thus, $\rho_s=0$ gives statistically independent surfaces and $\rho_s=1$ identical underlying realizations.

% We additionally consider a localized modification of the PSD,
% \begin{equation}
%     S_\zeta^{\rm 2D}(f)
%     \rightarrow
%     S_\zeta^{\rm 2D}(f)
%     \left[
%     1+
%     A_{\rm b}
%     \exp\left(
%     -\frac{\log_{10}^2(f/f_{\rm b})}
%     {2\sigma_{\rm b}^2}
%     \right)
%     \right],
%     \label{eq:psd_bump}
% \end{equation}
% which allows the effect of a characteristic spatial scale to be studied independently of the broadband PSD slope.

\section{Robustness of the MX107 analysis}
\label{app:MX107_robustness}

The application of Sec.~\ref{sec:aligo} combines quantities that are directly constrained by the shaker experiment with optical quantities that must be reconstructed numerically. In particular, the motion of the full baffle train is inferred from a sparse set of longitudinal sensors, while the absolute optical coupling depends on the test masses mirror maps and on the unresolved microscopic realization of each baffle surface. In this Appendix we quantify the impact of the main assumptions entering these two parts of the calculation and explain why the full complex optical field of the $213$ baffle system is not used directly.

\subsection{Dependence on the test mass mirror map}
\label{app:MX107_mirror_maps}

The factors $K_{i,\pm}$ entering Eq.~\eqref{eq:MX107_K} depend on the field scattered by the test masses toward each baffle and are consequently sensitive to the particular surface map. This dependence is especially relevant for the MX107 configuration because the two propagation directions need not contribute symmetrically. The baseline MX107 calculation uses the measured ITM04 and ETM08 maps corresponding to the Livingston X arm. To assess the sensitivity to the test-mass surface realization, we repeat the optical calculation replacing ETM08 by ETM10, while keeping all other inputs unchanged.

\begin{figure}[htbp]
    \centering
    \includegraphics[width=\columnwidth]{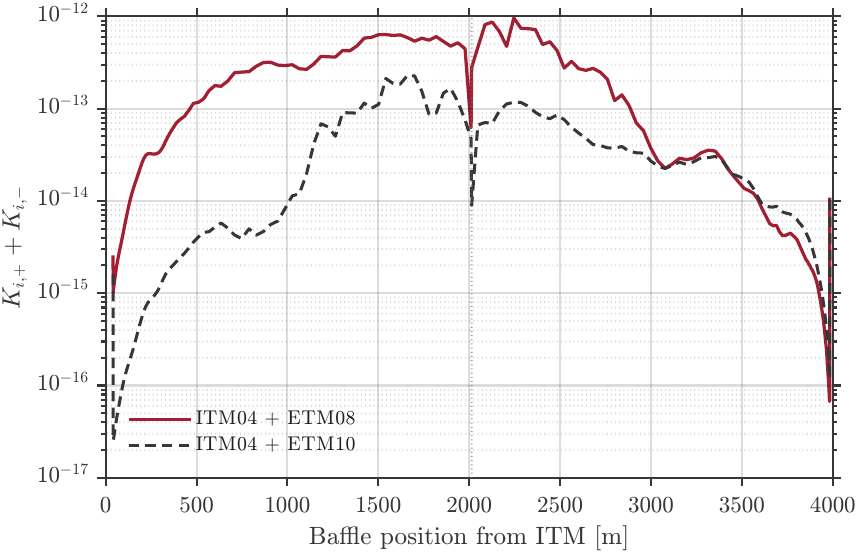}
    \caption{Total optical coupling factor $K_{i,+}+K_{i,-}$ along the Advanced LIGO X-arm baffle train for the ITM04+ETM08 and ITM04+ETM10 test-mass map combinations. The vertical dotted line indicates the position of baffle \#107.}
    \label{fig:MX107_mirror_map}
\end{figure}

Figure~\ref{fig:MX107_mirror_map} compares the resulting total geometrical coupling factor,
\begin{equation}
    K_i^{\rm tot}
    =
    K_{i,+}+K_{i,-},
    \label{eq:MX107_Ktot}
\end{equation}
along the complete baffle train. The ITM-side contribution is comparatively insensitive to the ETM map, whereas the counter-propagating contribution can change substantially over the first several kilometres of the arm. Consequently, the total $K_i$ obtained with ETM08 is considerably larger than that obtained with ETM10 over much of the region contributing to the MX107 feature.

The difference is not merely local. Replacing ETM08 by ETM10 reduces the $32-36$~Hz incoherent scattered-light rms from $3.91\times 10^{-24}$ to $1.74\times10^{-24}$, a reduction by a factor of approximately $2.25$ in amplitude. This shows that knowledge on the actual mirror surface maps is very important for these calculations.

\subsection{Reconstruction of the baffle motion}
\label{app:MX107_motion_reconstruction}

The shaker experiment provides displacement measurements at five longitudinal locations, whereas the optical calculation contains $213$ physical baffles. Our baseline model follows the experimental analysis of Ref.~\cite{Chick:2026qmp} and linearly interpolates the calibrated displacement time series between the measurement stations before evaluating the phase-wrapping of each baffle. Since the coherent terms depend on both amplitude and phase, it is important to verify that the inferred enhancement is not an artifact of this interpolation.

We repeat the complete calculation using two alternative reconstructions. In the first, each baffle is assigned the time series of its nearest measured sensor. In the second, the measured motion is transformed to the frequency domain and the complex Fourier amplitudes are interpolated along the arm before transforming back to the time domain. The latter construction therefore interpolates the mechanical amplitude and phase jointly rather than interpolating the displacement samples directly. 
% In all cases the full nonlinear factor $\exp[\pm4\pi i x_i(t)/\lambda]$ is subsequently evaluated, so phase wrapping is treated identically.

The resulting $32$--$36~{\rm Hz}$ predictions are summarized in Table~\ref{tab:MX107_motion_reconstruction}. We quote the incoherent result, the coherent result with independently distributed static optical phases, and the common phase model discussed in Sec.~\ref{sec:aligo}.

\begin{table}[htbp]
    \caption{Dependence of the predicted $32$--$36~{\rm Hz}$ scattered-light rms on the reconstruction of the baffle motion. Values are in units of $10^{-24}$.}
    \label{tab:MX107_motion_reconstruction}
    \begin{ruledtabular}
    \begin{tabular}{lccc}
        Reconstruction
        & Incoherent
        & Ind. phases
        & Common phase \\
        \hline
        Linear 
        & $4.00$
        & $3.73$
        & $19.09$ \\
        Nearest
        & $4.27$
        & $4.01$
        & $18.84$ \\
        Fourier
        & $3.54$
        & $3.35$
        & $14.89$
    \end{tabular}
    \end{ruledtabular}
\end{table}

The incoherent and independent phase predictions change by only approximately $10$--$15\%$ between the three prescriptions. The common-phase result is somewhat more sensitive, as expected because it retains the cross terms between the reconstructed motions, but even the most different reconstruction changes its amplitude by only about $22\%$ relative to the baseline. This is much smaller than the factor $\simeq5.1$ separating the incoherent prediction from the measured shaker component. The sparse longitudinal sampling therefore represents a relevant systematic uncertainty, but cannot by itself explain the anomalously large MX107 response.

\subsection{Coupling uncertainty and unresolved optical phases}
\label{app:MX107_modal_uncertainty}

A conceptually separate uncertainty arises from the microscopic baffle surface. The analytical factor $K_i$ fixes the characteristic power coupling scale but does not specify the particular modal overlap produced by one realization of the rough surface. As shown in Fig.~\ref{fig:Single_coupling_MC}, the explicit single baffle calculation produces a broad distribution around the analytical result. We parametrize this variation with Eq.~\ref{eq:MX107_q_main} and draw $q_i$ directly from the empirical single-baffle distribution. For the sample used here its median is $q_{50}=0.748$, with a $5$--$95\%$ interval
\begin{equation}
    q_{5-95}
    =
    0.050\text{--}3.230.
\end{equation}
The two propagation directions associated with the same physical baffle share the same underlying modal-realization factor in the baseline model. To test whether this empirical distribution is representative of the different optical paths entering the MX107 calculation, we repeat the single-baffle Monte Carlo for several deliberately different configurations.

\begin{figure}[htbp]
    \centering
    \includegraphics[width=\columnwidth]{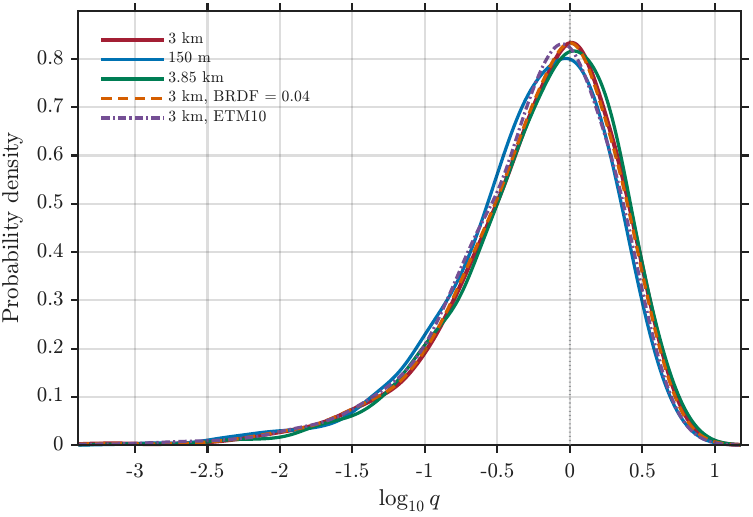}
    \caption{Robustness of the empirical modal coupling multiplier $q$ for representative single baffle configurations. The reference case uses a baffle at $3~{\rm km}$, the forward optical path, the ITM04+ETM08 test mass maps, and $\BRDFb=0.01~{\rm sr}^{-1}$. Additional curves probe a baffle at $150~{\rm m}$ using the reverse path, a baffle at $3.85~{\rm km}$ using the forward path, an increased $\BRDFb=0.04~{\rm sr}^{-1}$, and replacement of ETM08 by ETM10. Each distribution contains $5000$ surface realizations.}
    \label{fig:q_robustness}
\end{figure}

Figure~\ref{fig:q_robustness} compares the resulting distributions for five representative cases. In addition to the reference calculation at $z_b=3~{\rm km}$, using the ITM04+ETM08 maps and $\BRDFb=0.01~{\rm sr}^{-1}$, we consider a baffle close to the ITM using the counter propagating path, a baffle close to the ETM using the forward path, an increase of the BRDF to $0.04~{\rm sr}^{-1}$, and replacement of ETM08 by ETM10. The distributions are remarkably similar despite these changes.

The BRDF variation provides a particularly useful normalization check. Increasing $\BRDFb$ from $0.01$ to $0.04~{\rm sr}^{-1}$ increases the absolute coupling by exactly the expected factor of four, while the median realization-by-realization difference between the two normalized distributions is only $1.1\times10^{-2}$ in $\log_{10}q$. The shape of the stochastic multiplier is therefore essentially independent of the overall BRDF normalization. More generally, the modest variation observed across propagation distance, direction, and test-mass map supports using the reference single baffle distribution as a representative model for the unresolved modal coupling uncertainty of the full baffle train. We do not assume that the distributions are identical for every baffle, but Fig.~\ref{fig:q_robustness} shows that the realization-dependent spread is sufficiently stable across substantially different optical configurations for the reference distribution to provide a reasonable empirical uncertainty model.

Although this is a broad uncertainty for an individual baffle, its effect on the complete incoherent MX107 prediction is substantially smaller. Summing over the full train gives
\begin{equation}
    h_{\rm inc}
    =
    4.03\times10^{-24},
\end{equation}
with a $5$--$95\%$ interval of
\begin{equation}
    (3.52\text{--}4.58)\times10^{-24}.
\end{equation}
The large single baffle variance is therefore partially averaged over the many scattering surfaces contributing to the feature. Modal-amplitude uncertainty alone cannot populate the measured value at $2.04\times10^{-23}$.

In principle, the most complete calculation would avoid the statistical treatment of Eq.~\eqref{eq:MX107_q_main} as one would generate an explicit surface realization for every baffle, propagate each scattered field through the complete optical system, and obtain both the magnitude $\epsilon_{i,\pm}$ and the corresponding static phase $\phi_{i,\pm}$ directly from the complex modal overlap. For the full beamtube geometry, the relevant propagation includes large scattering angles over kilometre scale distances and FFT propagation tools do not provide a way to resolve the field on all  $213$ baffles. 

This impossibility of computing the phases of the scattered fields between baffles is important for the interpretation of Sec.~\ref{sec:aligo}, as the static optical phases are treated as unknown not because they are irrelevant, but because the calculation that would determine them simultaneously with the absolute coupling is not numerically reliable for the complete baffle train. In any case, the microscopic position of the baffles at the sub-wavelength scale cannot be known. Therefore, the statistical treatment of such phase is completely justified. The hybrid prescription of Eq.~\eqref{eq:MX107_K} retains the validated absolute coupling scale and the Monte Carlo derived realization-to-realization variance, while the phase correlation models of Sec.~\ref{sec:aligo} are used only to determine what organization of the otherwise unconstrained static phases would be required to reproduce the shaker measurement.

This construction also makes the interpretation of the MX107 result deliberately conservative. The measured mechanical time series, including their nonlinear phase wrapping and mutual correlations, are fixed by the experiment, the modal amplitudes are constrained by the validated $K_i$ calculation and by the single-baffle Monte Carlo, only the static relative optical phases are varied. The conclusion that kilometre scale phase correlation is required therefore does not follow from artificially increasing the individual baffle couplings or from a particular reconstruction of the shaker motion.

\end{document}